\documentclass[
  aps,prl,twocolumn,showpacs,
  superscriptaddress,noeprint,floatfix,
  longbibliography
]{revtex4-2}

\usepackage{amsmath,amssymb,amsfonts}
\usepackage{bm}
\usepackage{graphicx}
\usepackage{xcolor}
\usepackage[
  colorlinks=true,
  citecolor=blue,
  urlcolor=blue,
  linkcolor=blue
]{hyperref}

\begin{document}

\title{Riemann Curvature of the Quantum Metric from Dark-Band Injection Photocurrents}

\author{Yiming Liu}
\affiliation{School of Physics and Electronics, Hunan University, Changsha 410082, China}
\author{Shihao Zhang}
\thanks{Corresponding author: zhangshh@hnu.edu.cn}
\affiliation{School of Physics and Electronics, Hunan University, Changsha 410082, China}

\begin{abstract}
The quantum metric of a Bloch band defines a Riemannian geometry that can be nontrivial even at zero Chern number. We show that its Riemann curvature can be read from a nonlinear optical current generated by a dark band in a spin-coherent multiplet. The dark band has zero Berry curvature but dipole transitions to two bright partners, so a resonant third-order injection current draws on both channels. Balanced channels have pair curvatures that sum to minus the dark-band Riemann tensor; an imbalance yields a gauge-invariant extrinsic curvature measuring the bright-subspace embedding. In the coherent-state family this correction is predominantly imaginary and only its small real part enters the dc current, so weak deformations leave the measured curvature close to the Riemann tensor. The spin representation fixes the Gaussian curvature, so the line shape depends only on the metric determinant, and the frequency integral measures a determinant-weighted quantum volume. For a dice-lattice realization such as YCl, weak rim--rim hopping alters the integrated area by only about 9\%, consistent with the corrected sum rule and close to the uncorrected Riemann-curvature result, enabling all-optical single-band curvature spectroscopy.
\end{abstract}

\maketitle

\textit{Introduction.} The geometry of a Bloch band has two tiers. The first is the quantum geometric tensor (QGT) \cite{Provost1980,Resta2000,Xiao2010,Venuti2007,Matensor2010,Lee2024,Bule2018,Marzari1997,T2023,Graf2021,Gaogeometry2026}, whose real and imaginary parts are the quantum metric $g_{ij}$ and the Berry curvature $\Omega_{ij}$\cite{Berry1984}. It controls transport \cite{Ma2019,Gao2023,Liu2025,Kaplan2024,Das2023,Fang2024}and optical observables \cite{deJuan2017,Sodemann2015,zhang2026quantum,zhang2026third,li2026quantum,ghorai2025planar,xiang2025intrinsic,fu2026floquet,fukaya2025superconducting,Onishi2024,Chen2025,Resta2025optical,Jiang2025,Bzdu2026}, derivatives of the QGT give the leading corrections to these responses \cite{Wang2023}, and the QGT itself has been measured tomographically in superconducting qubits, polariton lattices, and solids \cite{Ozawa2018,Kolodrubetz2013,Tan2019,Gianfrate2020,Kang2025,Palumbo2018}. The second tier is the Riemannian curvature built from the metric: in two dimensions $R_{1212}$ is the only independent component and $K=R_{1212}/\det g$ is the Gaussian curvature \cite{Huang2025}.

\begin{figure}[t]
\includegraphics[width=0.5\textwidth]{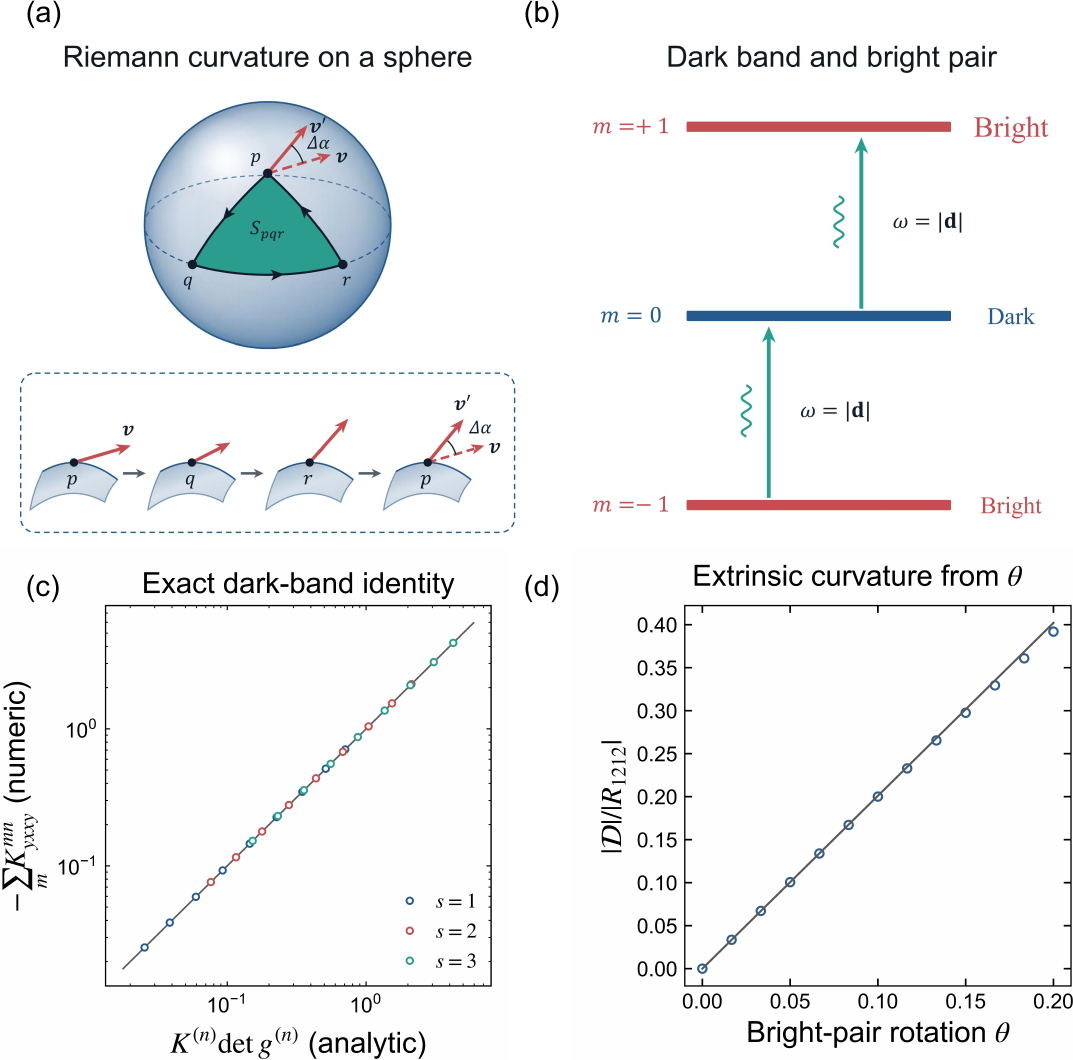}
\caption{Dark-band identity and curvature ruler. (a) A tangent vector parallel-transported around the geodesic triangle $p\to q\to r\to p$ on a sphere of radius $R_{\rm s}$ rotates by $\Delta\alpha=KA(S)$, with $K=1/R_{\rm s}^2$ the Gaussian curvature. (b) Level scheme: the dark band $m=0$ lies between the bright partners $m=\pm1$, and both transitions resonate at $\omega=|\mathbf d|$. (c) Numerical $-\sum_mK^{mn}_{yxxy}$ versus analytic $K^{(n)}\det g^{(n)}$ for $s=1,2,3$; the line is the identity. (d) $|\mathcal D|/|R_{1212}|$ versus bright-pair rotation angle $\theta$ at fixed $\mathbf k$, with the dark-band geometry $g^{(n)}$, $\Omega^{(n)}$, and $R^{(n)}$ held fixed.}
\label{fig:identity}
\end{figure}

The second tier is a differential-geometric object. Because $R_{1212}$ and $K$ are local differential invariants, topology is not required: a topologically trivial band can be curved, and a vanishing Chern number does not constrain the local curvature. On a sphere, parallel transport around a geodesic triangle rotates a tangent vector by $\Delta\alpha=KA(S)$, where $A(S)$ is the enclosed area [Fig.~\ref{fig:identity}(a)]. Spin-1 bands with vanishing Berry curvature provide simple examples with a full-rank metric and a nonzero $K$. A measurement of $R_{1212}$ would therefore reach geometry that the Chern number cannot see. So far this curvature has been accessed only indirectly: one reconstructs the QGT momentum by momentum and differentiates it, which requires phase-resolved wavefunctions and limits the accuracy. The question is whether a single optical response can couple directly to $R_{1212}$.

Here we show that it can, in the family $H(\mathbf k)=\mathbf d(\mathbf k)\cdot\mathbf S^{(s)}$ with integer $s\ge1$. The levels form a dark band $m=0$ and bright bands $m\ne0$. The dark band has zero Berry curvature, but dipole transitions to the $m=\pm1$ partners are allowed at $\omega=|\mathbf d|$, while states with $|m|>1$ carry no dark-band dipole. The injection current is the interference of the pair curvatures of these two channels. When the channels have equal dipole strength, opposite Berry curvature, and equal occupation, their sum collapses onto $-R^{(n)}_{1212}$ of the dark band, turning the current into a curvature readout. Away from balance the mismatch is a gauge-invariant extrinsic curvature. In the coherent-state family it is predominantly imaginary and only its small real part enters the helicity-odd current, so the measured curvature remains close to $R^{(n)}_{1212}$ even when the balance is only approximate. Because $K^{(n)}=2/[s(s+1)]$ is fixed by the spin representation, the injection rate follows $K^{(n)}\det g^{(n)}$ along the resonant contour and its frequency integral is a determinant-weighted quantum volume. We benchmark the proposal on the dice-lattice bands reported for the layered electride YCl \cite{Geng2026,Zhong2026}. There, weak rim--rim hopping changes the frequency integral by only about 9\%, consistent with the corrected sum rule and close to the uncorrected Riemann-curvature result.

\textit{Quantum geometry and the dark band.} For $N$-band Bloch states $|u_n(\mathbf k)\rangle$ the QGT is
\begin{equation}
Q^{(n)}_{ab}=\langle\partial_a u_n|(1-P_n)|\partial_b u_n\rangle
=\sum_{m\ne n}r^{a}_{nm}r^{b}_{mn},
\label{eq:QGT}
\end{equation}
with $P_n=|u_n\rangle\langle u_n|$ and $r^a_{nm}=i\langle u_n|\partial_a u_m\rangle$. Its real part defines $g^{(n)}_{ab}=\operatorname{Re}Q^{(n)}_{ab}$ and its imaginary part the Berry curvature $\Omega^{(n)}_{ab}=-2\operatorname{Im}Q^{(n)}_{ab}$. The metric measures quantum distance and the curvature measures phase; both arise from the same interband connections. The metric defines a Levi-Civita connection and a Riemann tensor. In two dimensions $R^{(n)}_{1212}$ is the single independent component, and wherever $\det g^{(n)}>0$ the Gaussian curvature is $K^{(n)}=R^{(n)}_{1212}/\det g^{(n)}$; at rank deficiency or degeneracy, $K^{(n)}$ is reached by a limiting procedure.

A two-level band already illustrates how second-order geometry works. For $H(\mathbf k)=\mathbf d(\mathbf k)\cdot\bm\sigma$ the normalized vector $\hat{\mathbf d}(\mathbf k)$ maps the Brillouin zone to the Bloch sphere, and
\begin{equation}
g_{ij}=\tfrac14\partial_i\hat{\mathbf d}\cdot\partial_j\hat{\mathbf d},\qquad
R_{1212}=4\det g,\qquad K=4
\label{eq:two_band_calibration}
\end{equation}
wherever the metric is full rank. The factor 4 is the Gaussian curvature of the two-band Fubini--Study sphere, whose radius is $1/2$. 

For $H(\mathbf k)=\mathbf d(\mathbf k)\cdot\mathbf S^{(s)}$ with integer $s\ge1$, the dark-band metric and curvature are
\begin{equation}
g^{(n)}_{ab}=\frac{s(s+1)}2\partial_a\hat{\mathbf d}\cdot\partial_b\hat{\mathbf d},
\qquad
K^{(n)}=\frac{2}{s(s+1)},
\label{eq:darkband_K}
\end{equation}
so $K^{(n)}=1,\tfrac13,\tfrac16$ for $s=1,2,3$, independent of the momentum dependence of $\mathbf d$. This is the SU(2) coherent-state metric: a common factor $s(s+1)/2$ rescales the round-sphere metric, and the dispersion enters only through $\hat{\mathbf d}(\mathbf k)$. The eigenstates are spin coherent states $|u_m(\hat{\mathbf d})\rangle=e^{-i\phi S_z}e^{-i\theta S_y}|s,m\rangle$, with $(\theta,\phi)$ the spherical angles of $\hat{\mathbf d}$; the $m=0$ member is the dark band. For $s=1$, $P_0=1-(\hat{\mathbf d}\cdot\mathbf S)^2$. The dark level is pinned at zero energy, and because $\mathbf d\cdot\mathbf S^{(s)}$ changes $m$ by at most one, only the $m=\pm1$ partners are dipole-connected and resonate at $\omega=|\mathbf d|$; states with $|m|>1$ carry no dark-band dipole. A pump at $\omega=|\mathbf d|$ therefore drives both channels symmetrically. Because $K^{(n)}$ is fixed by $s$ while the contour is fixed by $|\mathbf d(\mathbf k)|$, the spin representation acts as a curvature ruler for any band shape.

\textit{Pair-curvature readout.} Consider the resonant third-order injection current \cite{Ahn2022,Fregoso2019,Fregoso2020Erratum}. Its helicity-odd part is
\begin{equation}
\begin{aligned}
I(\omega)&=-\operatorname{Im}\sigma^{y;xxy}_{\rm inj}(\omega),\\
\sigma^{y;xxy}_{\rm inj}
&=\frac{\pi e^4}{6\Gamma\hbar^3}\sum_{m,n}\int_{\mathbf k}
\delta(\omega-\omega_{mn})\,f_{mn}\,iK^{mn}_{yxxy}+\cdots,
\end{aligned}
\label{eq:AGN13}
\end{equation}
where $n$ is the initial band, $m$ is the final band, $\omega_{mn}=\varepsilon_m-\varepsilon_n$, and $f_{mn}=f_n-f_m$ is the initial-minus-final occupation. The sum is organized by band pairs through the Hermitian pair curvature \cite{Ahn2022},
\begin{equation}
K^{mn}_{badc}=-i r^b_{nm}r^a_{mn}(\Omega^{(m)}_{dc}-\Omega^{(n)}_{dc}),
\label{eq:Kpair}
\end{equation}
with $\Omega^{(m)}_{dc}$ the Berry curvature of band $m$. Each pair term combines the two transition dipoles with the difference of the partner curvatures, so it measures the interference of two virtual paths and vanishes when those curvatures are equal. The helicity-odd current is the imaginary part of $\sigma$; with bands below the dark band filled, the dark band half-filled, and those above empty, both dark-adjacent transitions carry $f_{mn}=+\tfrac12$. The ellipsis collects connection, metric, and virtual-transition terms; in the small-$\Gamma$ injection regime they are subleading for this polarization channel (SM).

We evaluate the pair sum in the coherent-state multiplet. In the frame $\hat{\mathbf d}=\hat{\mathbf z}$ with $\partial_a\hat{\mathbf d}=(u_a,v_a,0)$, let $B=\hat{\mathbf d}\cdot(\partial_x\hat{\mathbf d}\times\partial_y\hat{\mathbf d})=u_xv_y-v_xu_y$ be the area density of the $\hat{\mathbf d}$ map and $c_s=s(s+1)/2=1/K^{(n)}$. The dipole products factorize as $r^a_{mn}r^b_{nm}=(\partial_a\hat{\mathbf d}\cdot\mathbf s_m)(\partial_b\hat{\mathbf d}\cdot\mathbf s_m^*)$ for $m=\pm1$, with $\mathbf s_{\pm1}=\tfrac12\sqrt{s(s+1)}(1,\mp i,0)$. The two terms are complex conjugates of equal magnitude, so
\begin{equation}
\sum_mK^{mn}_{yxxy}=-R^{(n)}_{1212}=-c_sB^2.
\label{eq:darkidentity}
\end{equation}
The pair sum of the dark band equals minus its Riemann tensor, the origin of the curvature ruler; Fig.~\ref{fig:identity}(c) confirms it for $s=1,2,3$, and Fig.~\ref{fig:identity}(b) shows the level scheme.

For a general $N$-band Hamiltonian the sum remains exact but no longer closes on the dark band:
\begin{equation}
\begin{aligned}
\sum_{m\ne n}K^{mn}_{badc}
&=-i\langle\partial_b n|(\hat\Omega_{dc}-\Omega^{(n)}_{dc})|\partial_a n\rangle,
\end{aligned}
\label{eq:general_identity}
\end{equation}
with $\hat\Omega_{dc}=\sum_m\Omega^{(m)}_{dc}P_m$. The remainder
\begin{equation}
\mathcal D^{(n)}_{badc}=R^{(n)}_{badc}
-i\langle\partial_b n|(\hat\Omega_{dc}-\Omega^{(n)}_{dc})|\partial_a n\rangle
\label{eq:defect}
\end{equation}
is a gauge-invariant extrinsic curvature, so $\sum_mK^{mn}_{badc}=-R^{(n)}_{badc}+\mathcal D^{(n)}_{badc}$. It is the second fundamental form of the dark band in the bright subspace: it depends on the interband dipoles and bright-band curvatures, data absent from the dark-band metric alone. It vanishes for the balanced dark band of Eq.~\eqref{eq:darkidentity} and for bands decoupled from the bright manifold.

Rotating the bright pair at fixed dark projector, $U_{\rm br}=e^{i\theta Q_{\rm br}}$ with $Q_{\rm br}=|u_{+1}\rangle\langle u_{-1}|+|u_{-1}\rangle\langle u_{+1}|$, leaves $P_n$ and hence $g^{(n)}$, $\Omega^{(n)}$, and $R^{(n)}$ unchanged while rotating the two bright states and changing their Berry curvatures. For the spin-1 pair in the frame $\hat{\mathbf d}=\hat{\mathbf z}$, $Q_{\rm br}=P_{\rm br}(S_x^2-S_y^2)P_{\rm br}$; since $S_x^2-S_y^2=\tfrac12(S_+^2+S_-^2)$ couples $m=+1$ to $m=-1$ and annihilates $m=0$, $\theta$ is the bright-pair mixing angle, and a perturbation $\lambda Q_{\rm br}$ gives $\tan2\theta=2\lambda/\Delta_{\rm br}$. This is a static change of basis inside the bright block. In a lattice model, it refers to a hopping between bright bands, realized by rim--rim hopping in the dice model or generated by strain or remote-orbital hybridization. At fixed $\mathbf k$ the mixing is controlled by an orbital-hopping amplitude; the part acting outside the bright block deforms the dark projector itself.

The extrinsic curvature vanishes if and only if, for the measured component,
\begin{equation}
i\langle\partial_y n|(\hat\Omega_{xy}-\Omega^{(n)}_{xy})|\partial_x n\rangle
=R^{(n)}_{1212}.
\label{eq:criterion}
\end{equation}
The bright-space operator between the tangent vectors then reproduces the area density $K^{(n)}\det g^{(n)}$. For the spin-$s$ multiplet this follows from three symmetry facts: the bright partners form a closed two-level block with $\Omega^{(\pm)}_{xy}=\mp B$; the Wigner--Eckart theorem gives equal dark-to-bright dipole norms; and the $|\Delta m|=1$ selection rule excludes all other bands from the dark-band dipole. The collapse is therefore a property of the multiplet, not of the dispersion, and holds whenever these conditions hold. Rotating the bright pair or mixing it with remote orbitals violates them and generates $\mathcal D$. The criterion cannot be written in dark-band geometry alone, since a bright-subspace rotation changes $\hat\Omega_{xy}$ and $\mathcal D$ while leaving $g^{(n)}$, $\Omega^{(n)}$, and $R^{(n)}$ untouched [Fig.~\ref{fig:identity}(d)].

The same algebra identifies which lattices realize the multiplet. With one orbital per site, the dice lattice is exact for any real staggered rim potential, because the hub--rim couplings to the two rim sites are the same Bloch function; the Lieb lattice is near-coherent near $\Gamma$. Three orbitals on one site realize the same matrix exactly for any complex hopping, and weak rim--rim hopping, unequal hub hoppings, or remote-orbital hybridization give near-coherent deformations with $\mathcal D$ linear in the perturbation. Two-band models form the separate exact class $\mathrm{Re}\,\mathcal D=0$.

\begin{figure}[t]
\centering                                              
\includegraphics[width=0.5\textwidth]{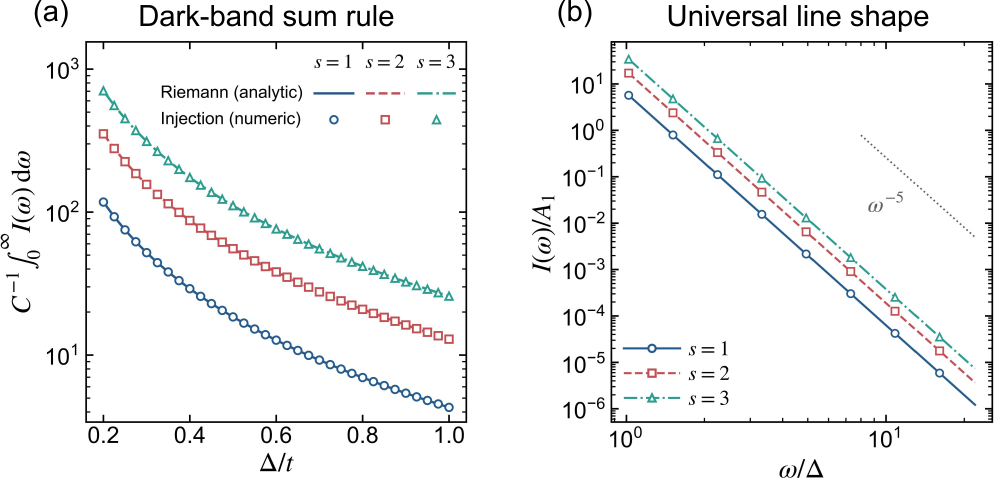}
\caption{Dark-band sum rule and universal line shape for $s=1,2,3$. (a) $C^{-1}\int_0^\infty I(\omega)\,d\omega$ versus $\Delta/t$, with $C=\pi e^4/12\Gamma\hbar^3$; symbols are the integrated injection response and lines the Riemann-curvature integral from the analytic quantum metric, both in units of $a^2$. (b) $I(\omega)/A_1$ versus $\omega/\Delta$ on log-log scales, with $A_1=\pi^2 e^4 v^2 \Delta^2/6\Gamma\hbar^3$ a common amplitude; the dotted line is the $\omega^{-5}$ guide.}
\label{fig:spectrum_revision}
\end{figure}

With these occupations and a vanishing extrinsic curvature, Eq.~\eqref{eq:AGN13} reduces to a line integral over the resonant contour:
\begin{equation}
I(\omega)=\frac{\pi e^4}{12\Gamma\hbar^3}
\oint_{|\mathbf d(\mathbf k)|=\omega}
\frac{R^{(n)}_{1212}(\mathbf k)\,dl}{|\nabla_{\mathbf k}|\mathbf d||}.
\label{eq:spectral}
\end{equation}
A finite linewidth replaces the delta function by a Lorentzian, which rounds the threshold and preserves the integrated weight. Equation~\eqref{eq:spectral} is the central result: the measured current is the local Riemann curvature integrated along a known contour with the coarea measure $\mathrm{d}l/|\nabla_{\mathbf k}|\mathbf d||$ as weight. Integrating over $\omega$ turns the contour into the full Brillouin zone,
\begin{equation}
\begin{aligned}
\int_0^\infty I(\omega)\,d\omega
&=\frac{\pi e^4}{12\Gamma\hbar^3}\int_{\rm BZ}R^{(n)}_{1212}(\mathbf k)\,d^2k=\frac{\pi e^4K^{(n)}}{12\Gamma\hbar^3}\mathcal V_{\rm det}^{(n)},\\
\mathcal V_{\rm det}^{(n)}&=\int_{\rm BZ}\det g^{(n)}\,d^2k.
\end{aligned}
\label{eq:quantum_volume}
\end{equation}
The weight is the squared area element $\det g^{(n)}$, so $\mathcal V_{\rm det}^{(n)}$ is a determinant-weighted quantum volume distinct from $\int\sqrt{\det g}\,d^2k$. Because $K^{(n)}$ is fixed by the spin representation, $I(\omega)$ resolves $\det g^{(n)}$ alone, and the spin sequence fixes its absolute scale. Figure~\ref{fig:spectrum_revision}(a) verifies Eq.~\eqref{eq:quantum_volume} for $s=1,2,3$ over the range of $\Delta/t$ shown.

For gapped linear model $\mathbf d=(vk_x,vk_y,\Delta)$ of coherent-state family, the contour integral is analytic:
\begin{equation}
I(\omega)=\frac{\pi^2e^4v^2\Delta^2}{6\Gamma\hbar^3K^{(n)}\omega^5}
\Theta(\omega-\Delta).
\label{eq:spectral_ruler}
\end{equation}
The step at the gap and the $\omega^{-5}$ tail are two independent signatures of the contour weight. On log-log axes the spectra are straight lines of slope $-5$ above the gap; the curves for $s=1,2,3$ are parallel, differ only by $1/K^{(n)}$, and at fixed $\mathbf d$ have amplitudes in the ratio $1{:}3{:}6$ [Fig.~\ref{fig:spectrum_revision}(b)]. For a two-band model, $\Omega$ of the two bands are equal and opposite and $\mathcal D=2ig_{xy}\Omega_{xy}$ is purely imaginary, so $\mathrm{Re}\,\mathcal D=0$, $K=4$, and $\det g=\Omega_{xy}^2/4$. Equation~\eqref{eq:quantum_volume} then reduces to $\int I\,d\omega=(\pi e^4/12\Gamma\hbar^3)\int_{\rm BZ}\Omega_{xy}^2d^2k$: the integrated injection current is the squared Berry curvature. Quantum-volume inequalities bound $\int\sqrt{\det g}$ by the Chern number \cite{Peotta2015}.

\begin{figure*}[t]
\includegraphics[width=\textwidth]{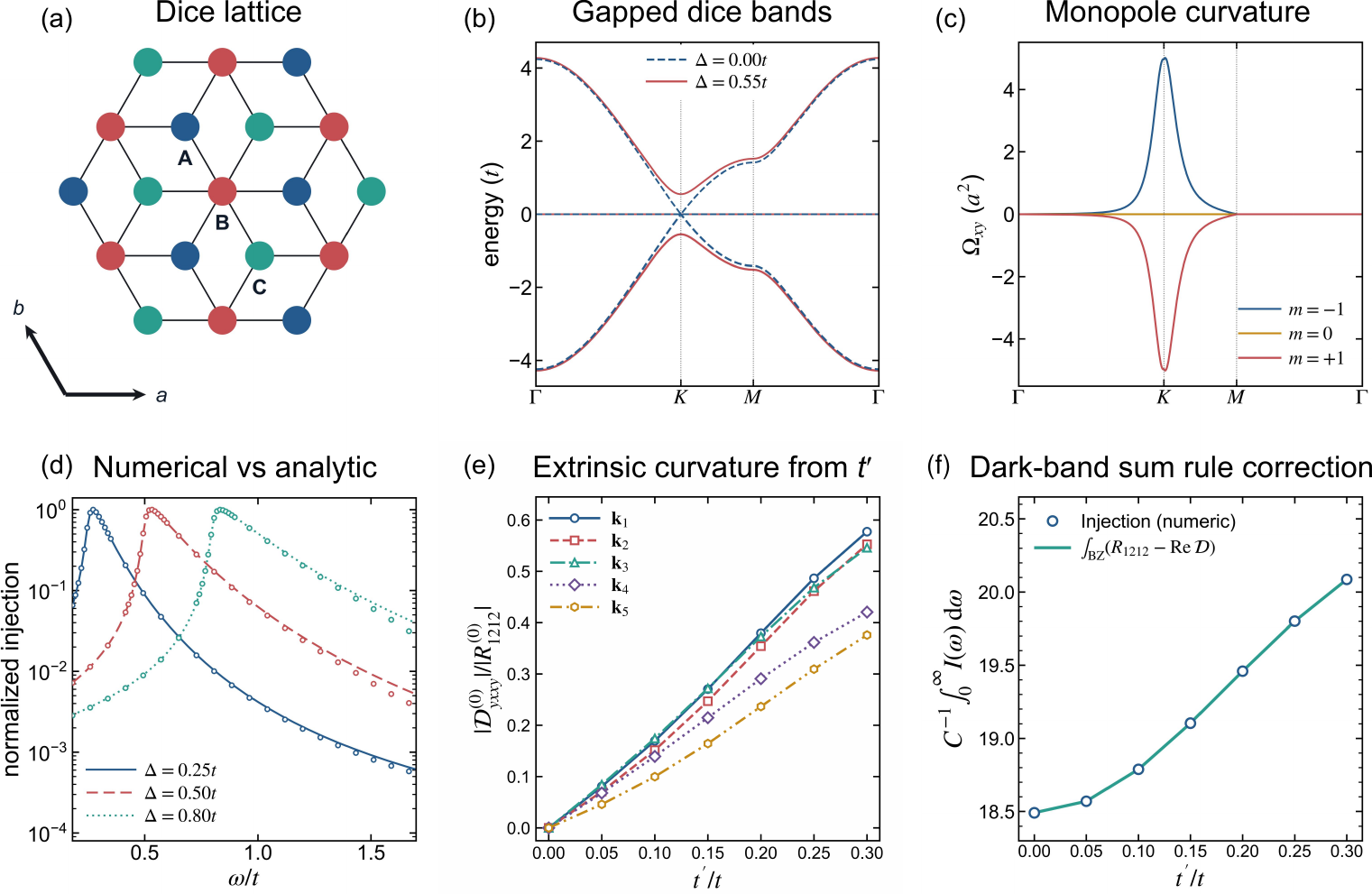}
\caption{Gapped dice-lattice benchmark and injection response. (a) Dice unit cell: hub $B$, rim $A,C$; hub--rim hopping $t$ and rim potentials $\pm\Delta$. (b) Bands along $\Gamma$--$K$--$M$--$\Gamma$ for $\Delta=0.00t$ and $0.55t$; the middle band is flat. (c) Berry curvature $\Omega_{xy}$ for $\Delta=0.55t$: the dark band $m=0$ vanishes and the partners $m=\pm1$ are opposite. (d) Normalized spectra for $\Delta/t=0.25,0.50,0.80$: circles are direct Brillouin-zone integration, lines the analytic result of Eq.~\eqref{eq:spectral_ruler} broadened and normalized to each numerical maximum; agreement holds near threshold. (e) Relative extrinsic curvature $|\mathcal D_{yxxy}^{(0)}|/|R_{1212}^{(0)}|$ versus $t'/t$ at five equally spaced momenta $\mathbf k_j=\mathbf K+0.15/a (\cos\beta_j,\sin\beta_j)$ and $\Delta=0.5t$. The blue, red, teal, purple, and gold curves correspond to $\beta_j=0^\circ,72^\circ,144^\circ,216^\circ,$ and $288^\circ$, respectively. (f) Corrected sum rule of Eq.~\eqref{eq:sm_defect_area} at $\Delta=0.5t$: circles are the integrated injection response and the line the geometric integral with extrinsic correction; the correction is small and the uncorrected sum rule already describes the measured area. Both in units of $a^2$,where $a$ is the lattice constant.}
\label{fig:dice}
\end{figure*}

\textit{Dice-lattice platform and prediction.} The dice ($\alpha$-T$_3$) lattice is the minimal realization of the $s=1$ case. One orbital per site on three sublattices, a hub and two rim sites, plays the role of the spin-1 states [Fig.~\ref{fig:dice}(a)]. A staggered rim potential $\pm\Delta$ and a common hopping $t$ give
\begin{equation}
\begin{aligned}
H_D(\mathbf k)&=d_xS_x+d_yS_y+\Delta S_z,\\
d_x+i d_y&=\sqrt2\,t\left[1+e^{i\mathbf k\cdot\mathbf a_1}+e^{i\mathbf k\cdot\mathbf a_2}\right],
\end{aligned}
\label{eq:dice_H_main}
\end{equation}
with $\mathbf d(\mathbf k)=(d_x,d_y,\Delta)$. This is exactly $H=\mathbf d\cdot\mathbf S^{(1)}$. Its middle band is the zero-energy dark band with $\Omega^{(0)}_{xy}=0$ and $K^{(0)}=1$ wherever the metric is full rank, while the two dispersive partners carry opposite monopole curvature [Figs.~\ref{fig:dice}(b) and~\ref{fig:dice}(c)].

The layered electride YCl has recently emerged as a dice-lattice platform \cite{Geng2026,Zhong2026}. ARPES resolves a nearly flat dice band at the Fermi level together with its dispersive partners, and the near-Fermi spectrum is captured by a dice tight-binding model \cite{Geng2026}. 
Figure~\ref{fig:dice}(d) compares normalized spectra for three gaps with Eq.~\eqref{eq:spectral_ruler}; the peak positions track $\Delta$ and the analytic and numerical line shapes agree near threshold. The ratio of the peak positions is a material-independent test of the scaling law, while measured linear absorption fixes the absolute geometry factor. A weak rim--rim hopping $t'$ breaks the coherent condition and generates an extrinsic curvature growing linearly with $t'$ [Fig.~\ref{fig:dice}(e)]. This curvature is predominantly imaginary, and only its real part enters the helicity-odd area sum rule. As $t'/t$ increases from 0 to 0.3, the integrated area $C^{-1}\int I(\omega)\,d\omega$ rises from 18.5 to 20.1 in units of $a^2$, about 9\%, and follows the corrected integral $C^{-1}\int(R^{(0)}_{1212}-\mathrm{Re}\,\mathcal D^{(0)}_{yxxy})\,d^2k$ throughout [Fig.~\ref{fig:dice}(f)]. The uncorrected Riemann-curvature sum rule therefore remains a good approximation, and the measured area reproduces the Riemann curvature even when the coherent condition is only approximately satisfied.

\textit{Measuring the Riemann curvature.} The injection current is odd in helicity and odd in bias, while the main backgrounds are even in at least one of them. A double lock-in in helicity and bias therefore isolates it,
\begin{equation}
I_{\rm lock}=\frac14\bigl[I(+,+)-I(+,-)-I(-,+)+I(-,-)\bigr],
\label{eq:lockin}
\end{equation}
where the first sign is helicity and the second bias polarity. Heating is even in both, linear photovoltaic is even in helicity and odd in bias, and magnetic circular dichroism is odd in helicity and even in bias; the injection channel is the only one odd in both. The corresponding dc Hall current is
\begin{equation}
j_y^{(3),DC}=\frac12|E_x^\omega|^2E_x^{dc}
\operatorname{Im}\sigma^{y;xxy}_{\rm inj}(\omega),
\label{eq:allelec}
\end{equation}
which reverses under either helicity or bias reversal. With $I(\omega)=-\operatorname{Im}\sigma^{y;xxy}_{\rm inj}$, Eq.~\eqref{eq:allelec} is the all-electrical readout: the dc Hall current is the local Riemann curvature integrated along the constant-gap contour with the measure $\mathrm{d}l/|\nabla_{\mathbf k}|\mathbf d||$. Scanning $\omega$ sweeps that contour through the zone, so the spectrum maps $R^{(n)}_{1212}$ on a known contour, and the contour weight fixes the absolute scale because $K^{(n)}$ is fixed by the spin representation. The coherent multiplet makes the curve self-calibrating: its line shape, including the gap edge, the $\omega^{-5}$ tail, and the gap-squared collapse of Eq.~\eqref{eq:spectral_ruler}, tests the contour weight; its frequency integral measures the curvature-weighted volume of Eq.~\eqref{eq:quantum_volume}; and the $1{:}3{:}6$ amplitude ratio for $s=1,2,3$ tests the spin representation that sets $K^{(n)}$.

\textit{Size and role of the extrinsic curvature.} The measured amplitude is $R^{(n)}_{1212}-\mathrm{Re}\,\mathcal D^{(n)}_{yxxy}$; the imaginary part is a metric--curvature cross term and drops out of the area sum rule. In a two-band model $\mathcal D=2ig_{xy}\Omega_{xy}$ is purely imaginary, so the correction vanishes even when the imaginary part is large [Fig.~\ref{fig:defect}(c)]; in the coherent-state family it vanishes by the selection rule. Near that limit a weak bright-pair rotation makes the imaginary part linear in the rotation angle and the real part quadratic, so the error in dropping the extrinsic curvature is second order in the deformation [Fig.~\ref{fig:defect}(b)]. Away from this limit, a generic multiband Hamiltonian can have $\mathrm{Re}\,\mathcal D$ comparable to $R$; the signal then fixes only $R-\mathrm{Re}\,\mathcal D$, which can be separated by an independent determination of $R$, such as a dark-band QGT measurement or a material calculation of the bright-space operator.

\textit{Conclusion.} The pair curvatures of the two dark-adjacent channels of a spin-coherent multiplet add up to minus the Riemann tensor of the dark band. In the coherent-state family the spin representation fixes $K^{(n)}=2/[s(s+1)]$, so the injection spectrum determines the metric determinant along a resonant contour and its frequency integral measures a determinant-weighted quantum volume. Incomplete balance produces an extrinsic curvature that is predominantly imaginary and only weakly enters the dc current, so weak deformations preserve this single-band curvature readout. On the gapped dice lattice, the flat band realizes the $s=1$ dark band and reproduces the predicted gap edge and $\omega^{-5}$ tail; a weak rim--rim hopping $t'\le0.3t$ changes the integrated area by about 9\%, consistent with the corrected sum rule and close to the uncorrected Riemann-curvature result. 


\textit{Acknowledgments.} This work is supported by the National Key Research and Development Program of China (Grant No. 2024YFA1410300), the National Natural Science Foundation of China (Grant No. 12304217), the Natural Science Foundation of Hunan Province (Grant No. 2025JJ60002), and the Fundamental Research Funds for the Central Universities (Grant No. 531119200247).

\clearpage
\onecolumngrid
\begin{center}
{\bfseries\large Supplemental Material}\\[2pt] {\large Riemann Curvature of the Quantum Metric from Dark-Band Injection Photocurrents}
\end{center}

\appendix
\setcounter{equation}{0}
\renewcommand{\theequation}{S\arabic{equation}}
\renewcommand{\theHequation}{supp.\arabic{equation}}
\setcounter{figure}{0}
\renewcommand{\thefigure}{S\arabic{figure}}
\renewcommand{\theHfigure}{supp.\arabic{figure}}
\setcounter{table}{0}
\renewcommand{\thetable}{S\arabic{table}}
\renewcommand{\theHtable}{supp.\arabic{table}}

\section{Curvature identities and model details}
\label{app:R}

The Riemann tensor in two dimensions has a single independent component. Evaluating $R_{1212}=g_{1a}(\partial_1\Gamma^a_{22} -\partial_2\Gamma^a_{12}+\Gamma^a_{1e}\Gamma^e_{22}-\Gamma^a_{2e}\Gamma^e_{12})$ with the Christoffel symbols defined below gives, in coordinates $(x,y)=(1,2)$,
\begin{equation}
R_{1212}=\tfrac12\bigl(2\partial_x\partial_y g_{xy}-\partial_x^2g_{yy}-\partial_y^2g_{xx}\bigr)
+g^{ef}\bigl(\Gamma_{f,xy}\Gamma_{e,xy}-\Gamma_{f,xx}\Gamma_{e,yy}\bigr),
\label{eq:R1212_full}
\end{equation}
with $\Gamma_{f,ab}=\tfrac12(\partial_ag_{bf}+\partial_bg_{af}-\partial_fg_{ab})$ the Christoffel symbols of the first kind. The sign of the linear part is fixed by the flat metric $ds^2=dx^2+x^2dy^2$ in polar-like coordinates, for which Eq.~\eqref{eq:R1212_full} returns $R_{1212}=0$. 

Both curvature identities used in the Letter follow from a single formula for the quantum geometric tensor of a coherent state of spin $s$. Fix $s$ (integer or half-integer), a unit vector $\hat{\mathbf n}=\mathbf d/|\mathbf d|$, and the eigenstate $|u_m(\hat{\mathbf n})\rangle$ of $\hat{\mathbf n}\cdot\mathbf S$ with eigenvalue $m$. The derivative of the state contains the generator of the rotation that tilts $\hat{\mathbf n}$,
\begin{equation}
(1-P_m)|\partial_a u_m\rangle=-i(\hat{\mathbf n}\times\partial_a\hat{\mathbf n})\cdot\mathbf S\,|u_m\rangle ,
\label{eq:sm_deriv}
\end{equation}
because a change $\delta\hat{\mathbf n}$ is produced by the rotation $\exp(-i\delta\bm\alpha\cdot\mathbf S)$ with $\delta\bm\alpha=\hat{\mathbf n}\times\delta\hat{\mathbf n}$, which maps the eigenstate at $\hat{\mathbf n}$ to the eigenstate at $\hat{\mathbf n}+\delta\hat{\mathbf n}$ up to $O(\delta\hat{\mathbf n}^2)$; the part proportional to $|u_m\rangle$ is annihilated by $1-P_m$. Hence
\begin{equation}
Q^{(m)}_{ab}=\langle u_m|(\hat{\mathbf n}\times\partial_a\hat{\mathbf n})\cdot\mathbf S\,
(\hat{\mathbf n}\times\partial_b\hat{\mathbf n})\cdot\mathbf S|u_m\rangle .
\label{eq:sm_Qcoh}
\end{equation}

For the product of two spin components, rotate to the frame $\hat{\mathbf n}=\hat{\mathbf z}$ and use $\mathbf S_z|m\rangle=m|m\rangle$. The diagonal and off-diagonal elements are
\begin{equation}
\langle S_x^2\rangle=\langle S_y^2\rangle=\tfrac12\langle S_+S_-+S_-S_+\rangle=\tfrac12[s(s+1)-m^2],
\qquad
\langle S_xS_y\rangle=\frac{1}{2i}\langle S_z\rangle=\frac{im}{2},
\label{eq:sm_sisj}
\end{equation}
and $\langle S_yS_x\rangle=-im/2$. Covariantly,
\begin{equation}
\langle S_iS_j\rangle=A_m\,\delta_{ij}+\frac{im}{2}\,\epsilon_{ijk}\hat n_k,
\qquad
A_m=\frac{s(s+1)-m^2}{2}.
\label{eq:sm_A}
\end{equation}
Write $\mathbf w_a=\partial_a\hat{\mathbf n}$ and $\mathbf v_a=\hat{\mathbf n}\times\mathbf w_a$. Both $\mathbf v_a$ are tangent to the sphere, so $\mathbf v_a\cdot\mathbf v_b=\mathbf w_a\cdot\mathbf w_b$ and $(\mathbf v_a\times\mathbf v_b)\cdot\hat{\mathbf n}=(\mathbf w_a\times\mathbf w_b)\cdot\hat{\mathbf n}\equiv B\epsilon_{ab}$, with $B=\hat{\mathbf n}\cdot(\partial_x\hat{\mathbf n}\times\partial_y\hat{\mathbf n})$. Inserting Eq.~\eqref{eq:sm_A} into Eq.~\eqref{eq:sm_Qcoh} gives the quantum geometric tensor of the coherent state,
\begin{equation}
Q^{(m)}_{ab}=A_m\,\mathbf w_a\cdot\mathbf w_b+\frac{im}{2}B\,\epsilon_{ab},
\qquad
g^{(m)}_{ab}=A_m\,\partial_a\hat{\mathbf n}\cdot\partial_b\hat{\mathbf n},
\qquad
\Omega^{(m)}_{xy}=-mB,
\label{eq:sm_Qresult}
\end{equation}
where the real and imaginary parts are read with Eq.~(1) of the main text.

The metric is a constant multiple of the pullback $h_{ab}=\partial_a\hat{\mathbf n}\cdot\partial_b\hat{\mathbf n}$ of the round-sphere metric, with $\det h=B^2$. Two elementary facts give its curvature. First, for $g_{ab}=A\,h_{ab}$ with constant $A>0$ the Christoffel symbols are unchanged,
\begin{equation}
\Gamma^{c}_{ab}(Ah)=\tfrac12 (Ah)^{cd}\bigl(\partial_a Ah_{bd}+\partial_b Ah_{ad}-\partial_d Ah_{ab}\bigr)=\Gamma^{c}_{ab}(h),
\label{eq:sm_scaleGamma}
\end{equation}
so $R^{c}{}_{dab}$ is unchanged, $R_{abcd}=g_{ce}R^{e}{}_{dab}$ picks up one factor $A$, and $\det g=A^2\det h$ picks up two. Hence
\begin{equation}
K(g)=\frac{R_{1212}(g)}{\det g}=\frac{A\,R_{1212}(h)}{A^2\det h}=\frac{K(h)}{A}.
\label{eq:sm_scaling}
\end{equation}
Second, the unit sphere has $K=1$. For $h=d\theta^2+\sin^2\theta\,d\varphi^2$ one has $\det h=\sin^2\theta$, and inserting $h_{\theta\theta}=1$, $h_{\varphi\varphi}=\sin^2\theta$, $\partial_\theta^2h_{\varphi\varphi}=2\cos2\theta$, $\Gamma_{\varphi,\theta\varphi}=\sin\theta\cos\theta$ and $\Gamma_{f,\theta\theta}=0$ into Eq.~\eqref{eq:R1212_full} gives
\begin{equation}
R_{1212}(h)=\tfrac12\bigl(0-2\cos2\theta-0\bigr)+\sin^{-2}\theta\,\sin^2\theta\cos^2\theta
=\sin^2\theta=\det h,
\label{eq:sm_sphereR}
\end{equation}
that is, $K(h)=1$. Combining the two facts, and using $\det g^{(m)}=A_m^2B^2$,
\begin{equation}
K^{(m)}=\frac{1}{A_m}=\frac{2}{s(s+1)-m^2},
\qquad
R^{(m)}_{1212}=K^{(m)}\det g^{(m)}=A_mB^2 .
\label{eq:sm_Kproof}
\end{equation}

Two cases are used in the Letter. (i) For the two-band Hamiltonian $H=\mathbf d\cdot\bm\sigma$ the upper and lower bands are the coherent states $m=\pm\tfrac12$ of $s=\tfrac12$, so $A_{1/2}=\tfrac14$, $g^{(\pm)}_{ab}=\tfrac14\partial_a\hat{\mathbf n}\cdot\partial_b\hat{\mathbf n}$, $K^{(\pm)}=4$ and
\begin{equation}
R^{(\pm)}_{1212}=4\det g^{(\pm)}=\bigl(\Omega^{(\pm)}_{xy}\bigr)^2,
\label{eq:sm_4detg}
\end{equation}
since $\det g^{(\pm)}=\tfrac1{16}B^2$ and $\Omega^{(\pm)}_{xy}=\mp\tfrac12B$. (ii) For the dark band $m=0$ of $H=\mathbf d\cdot\mathbf S^{(s)}$, $A_0=\tfrac12s(s+1)\equiv c_s$, so $g^{(0)}_{ab}=c_s\partial_a\hat{\mathbf n}\cdot\partial_b\hat{\mathbf n}$, $\Omega^{(0)}_{xy}=0$, and
\begin{equation}
K^{(0)}=\frac{1}{c_s}=\frac{2}{s(s+1)},
\qquad
R^{(0)}_{1212}=c_sB^2=\frac{s(s+1)}{2}B^2 .
\label{eq:sm_Kspin}
\end{equation}
Equation~\eqref{eq:sm_Kspin} is the curvature that the pair sum of Eq.~\eqref{eq:pair_sum} reproduces, $\sum_mK^{mn}_{yxxy}=-c_sB^2=-R^{(n)}_{1212}$, and Eqs.~\eqref{eq:sm_4detg} and~\eqref{eq:sm_Kspin} are the two identities quoted in the main text. The same formula gives the general coherent-state band $K^{(m)}=2/[s(s+1)-m^2]$, which reduces to $K=4$ for $s=\tfrac12$, $m=\pm\tfrac12$ and to $K=1$ for $s=1$, $m=0$. The numerical evaluation of Eq.~\eqref{eq:R1212_full} on the same models reproduces Eqs.~\eqref{eq:sm_4detg} and~\eqref{eq:sm_Kspin} to the discretization error.

The Chern number $C=(1/2\pi)\int_{\rm BZ}\Omega_{xy}\,d^2k$ and the local Gaussian curvature $K=R_{1212}/\det g$ answer different questions. The first is a global Berry-phase invariant, the second a differential invariant of the quantum metric. The definition of $K$ involves only the metric, and a nonzero Chern number does not fix $K$ at a given momentum. For a two-band model, Eq.~\eqref{eq:two_band_calibration} gives $K=4$ at every point where $\det g>0$, whether the band is trivial or non-trivial. A massive Dirac model with the same sign of the mass in both valleys has $C=0$, yet its Berry curvature is nonzero away from the gap-closing points and its quantum metric still has $K=4$. A spin-1 dark band is an even sharper example: its Berry curvature and Chern number vanish identically, while $K^{(n)}=1$ whenever the normalized vector $\hat{\mathbf d}(\mathbf k)$ has a nonzero two-dimensional Jacobian.


\subsection{Multi-band model details}
\label{app:models}

\textbf{Spin-1 model.} For $H(\mathbf k)=\mathbf d(\mathbf k)\cdot\mathbf S$ with $\mathbf d=(k_x,\alpha k_y,\Delta)$ and the spin-1 matrices $\mathbf S$, the dark-band projector is $P_0=1-(\hat{\mathbf d}\cdot\mathbf S)^2$, since $(\hat{\mathbf d}\cdot\mathbf S)^2$ has eigenvalues $1,0,1$. Evaluating $Q^{(0)}_{ij}=\operatorname{Tr}[P_0\,\partial_iP_0\,\partial_jP_0]$ symbolically gives $g^{(0)}_{ij}=\partial_i\hat{\mathbf d}\cdot\partial_j\hat{\mathbf d}$ exactly, and the dispersive-band metrics follow from the completeness relation, $g^{(\pm)}_{ij}=\tfrac12\,\partial_i\hat{\mathbf d}\cdot\partial_j\hat{\mathbf d}$. The dark-band Berry curvature vanishes identically, while the dispersive bands carry monopole curvature $\Omega^{(\pm)}_{xy}=\mp\alpha\Delta/|\mathbf d|^3$. Hence $K^{(0)}=1$ and $K^{(\pm)}=2$, independent of $\alpha$ and $\Delta$.

For general integer $s\ge1$, the dark band $n$ of $H=\mathbf d\cdot\mathbf S^{(s)}$ has states that are the $m=0$ coherent states of $\hat{\mathbf d}$; its metric is the constant-rescaled round-metric pullback of Eq.~\eqref{eq:darkband_K}, with $K^{(n)}=2/[s(s+1)]$.

\textbf{Dice lattice.} The gapped dice ($\alpha$-T$_3$) lattice is
\begin{equation}
H_D(\mathbf k)=\begin{pmatrix}
\Delta&t d(\mathbf k)&0\\
t d^*(\mathbf k)&0&t d(\mathbf k)\\
0&t d^*(\mathbf k)&-\Delta
\end{pmatrix},
\label{eq:dice_H}
\end{equation}
with $d(\mathbf k)=1+e^{i\mathbf k\cdot\mathbf a_1}+e^{i\mathbf k\cdot\mathbf a_2}$ and $\mathbf a_1,\mathbf a_2$ the honeycomb basis vectors. Equation~\eqref{eq:dice_H} is unitarily equivalent to $H=\mathbf D\cdot\mathbf S$ with $D_x+iD_y=\sqrt2\,t\,d(\mathbf k)$ and $D_z=\Delta$. Its spectrum is $E=0,\pm\sqrt{2t^2|d|^2+\Delta^2}$. The $m=0$ band is flat at zero energy and has the normalized eigenvector $|u_0\rangle=\mathcal N^{-1}\bigl(1,\,-\Delta/[td(\mathbf k)],\,-d^*(\mathbf k)/d(\mathbf k)\bigr)$ with $\mathcal N^2=2+\Delta^2/(t^2|d|^2)$ for $d\ne0$, which reduces to $(d,0,-d^*)/(\sqrt2|d|)$ at $\Delta=0$.

For $\Delta=0$, write $d=|d|e^{i\varphi}$. The dark-band QGT is
\begin{equation}
Q^{(0)}_{ij}=\partial_i\varphi\,\partial_j\varphi,\qquad
\det g^{(0)}\equiv0,\qquad\Omega^{(0)}_{xy}\equiv0.
\label{eq:dice_metric}
\end{equation}
This metric is rank one, so $K$ is undefined; the formal metric distance density $|\nabla\varphi|$ diverges at the two Dirac points $K,K'$ where $d\to0$.

For $\Delta\ne0$, define $\hat{\mathbf D}=\mathbf D/|\mathbf D|$ and $B=\hat{\mathbf D}\cdot(\partial_x\hat{\mathbf D}\times\partial_y\hat{\mathbf D})$. The dark-band metric is the pullback of the round-sphere metric,
\begin{equation}
g^{(0)}_{ij}=\partial_i\hat{\mathbf D}\cdot\partial_j\hat{\mathbf D},\qquad
\det g^{(0)}=B^2,\qquad K^{(0)}=1,
\label{eq:dice_gapped_metric}
\end{equation}
wherever the pullback is rank two. The dark-band Berry curvature is $\Omega^{(0)}_{xy}=0$, while the two dispersive partners have $\Omega^{(\pm)}_{xy}=\mp B$. Thus a nonzero $\Delta$ both opens the Dirac gap and promotes the flat-band metric from rank one to the full spin-1 coherent-state geometry. Figure~\ref{fig:dice} of the main text shows the bands, partner curvatures, and the Brillouin-zone injection spectrum of this lattice model.

\section{Third-order response, gauge invariance, and pair-curvature identities}
\label{app:rho3}

In the length gauge ($H_{\rm int}=-e\mathbf r\cdot\mathbf E$), the single-particle density matrix obeys $i\hbar\partial_t\rho=[H_0-e\mathbf r\cdot\mathbf E,\rho]$. Expanding $\rho=\sum_N\rho^{(N)}$ in powers of the field and Fourier-transforming gives the standard hierarchy
\begin{align}
\rho^{(1)}_{nm}(\omega)&=-e\frac{f_{mn}}{\hbar\omega-\varepsilon_{mn}+i\eta}\,
\mathbf r_{nm}\!\cdot\!\mathbf E(\omega),\label{eq:rho1}\\[4pt]
\rho^{(2)}_{nm}(\omega_{12})&=-\frac{e}{\hbar\omega_{12}-\varepsilon_{mn}+i\eta}
\sum_l\bigl[\mathbf r_{nl}\!\cdot\!\mathbf E_1\,\rho^{(1)}_{lm}(\omega_2)
-\rho^{(1)}_{nl}(\omega_2)\,\mathbf r_{lm}\!\cdot\!\mathbf E_1\bigr]_{\rm sym},
\label{eq:rho2}\\[4pt]
\rho^{(3)}_{nm}(\omega_\Sigma)&=-\frac{e}{\hbar\omega_\Sigma-\varepsilon_{mn}+i\eta}
\Bigl[\sum_l \mathbf r_{nl}\!\cdot\!\mathbf E_1\,\rho^{(2)}_{lm}(\omega_{23})
-\rho^{(2)}_{nl}(\omega_{23})\,\mathbf r_{lm}\!\cdot\!\mathbf E_1\Bigr]_{\rm sym},
\label{eq:rho3}
\end{align}
with $\omega_{12}=\omega_1+\omega_2$, $\omega_\Sigma=\omega_1+\omega_2+\omega_3$, $f_{mn}=f_n-f_m$, and $\varepsilon_{mn}=\varepsilon_m-\varepsilon_n$. Iterating to third order gives the third-order current $j^{(3)}_a=-e\sum_{\mathbf k,nm}v^a_{mn}\rho^{(3)}_{nm}$, which defines $\sigma^{(3)}_{abcd}$ via $j^{(3)}_a=\sigma^{(3)}_{abcd}E_bE_cE_d$, with interband velocity $v^a_{nm}=\hbar^{-1}\varepsilon_{mn}r^a_{nm}$ ($n\ne m$). Each virtual transition contributes a simple pole $(\hbar\omega_\Sigma-\varepsilon_{mn}+i\eta)^{-1}$; the third-order response of a three-step chain is a product of three such simple poles. The resonant injection term of Eq.~\eqref{eq:AGN13} is the energy-conserving part of this hierarchy, derived in Ref.~\cite{Ahn2022}.

\textbf{Gauge invariance.} A gauge transformation $|u_n(\mathbf k)\rangle\to e^{i\theta_n(\mathbf k)}|u_n(\mathbf k)\rangle$ changes the phases of the Bloch states but no physical observable. We verify this property for the building blocks of the response, then for the pair curvature, for the extrinsic curvature, and for the complete third-order coefficient.

The two kinds of connection transform differently. Inserting the phases into $r^a_{nm}=i\langle u_n|\partial_a u_m\rangle$ and into $\xi^a_n=i\langle u_n|\partial_a u_n\rangle$ gives
\begin{equation}
r^a_{nm}\to e^{i(\theta_m-\theta_n)}r^a_{nm}\quad(n\ne m),\qquad
\xi^a_n\to\xi^a_n-\partial_a\theta_n ,
\label{eq:sm_gauge}
\end{equation}
because $\partial_a\bigl(e^{i\theta_n}|u_n\rangle\bigr)=e^{i\theta_n}\bigl(\partial_a|u_n\rangle+i\partial_a\theta_n|u_n\rangle\bigr)$ and the second term is diagonal in the band index. Three built-in combinations are invariant. The quantum metric $g^{(n)}_{ab}=\operatorname{Re}\sum_{m\ne n}r^a_{nm}r^b_{mn}$ is invariant because each term is a product of a phase factor and its inverse. The Berry curvature $\Omega^{(n)}_{ab}=\partial_a\xi^b_n-\partial_b\xi^a_n$ is invariant because the shift $-\partial_a\theta_n$ is a gradient and mixed partial derivatives commute. The projector $P_n=|u_n\rangle\langle u_n|$ is invariant because the bra and the ket carry opposite phases.

The pair curvature is invariant. Substituting Eq.~\eqref{eq:sm_gauge} into Eq.~\eqref{eq:Kpair} gives
\begin{equation}
K^{mn}_{badc}\to-i\,e^{i(\theta_m-\theta_n)}r^b_{nm}\,e^{i(\theta_n-\theta_m)}r^a_{mn}(\Omega^{(m)}_{dc}-\Omega^{(n)}_{dc})=K^{mn}_{badc},
\label{eq:sm_gauge_pair}
\end{equation}
so the phases of the two interband connections cancel. Every term of the sum in Eq.~\eqref{eq:AGN13} is therefore invariant, and so are the occupation factor $f_{mn}$, the energy-conserving delta function, and the transition frequency $\omega_{mn}$.

The extrinsic curvature is also invariant. The bright-space operator $\hat\Omega_{dc}=\sum_m\Omega^{(m)}_{dc}P_m$ is a sum of invariant curvatures weighted by invariant projectors. The tangent vector $|\partial_a n\rangle=(1-P_n)|\partial_a u_n\rangle$ acquires only the phase of $|u_n\rangle$, since the term proportional to $|u_n\rangle$ is annihilated by $1-P_n$:
\begin{equation}
|\partial_a n\rangle\to e^{i\theta_n}|\partial_a n\rangle,\qquad
\langle\partial_b n|\to e^{-i\theta_n}\langle\partial_b n| .
\label{eq:sm_gauge_tangent}
\end{equation}
The two phases cancel in $\langle\partial_b n|(\hat\Omega_{dc}-\Omega^{(n)}_{dc})|\partial_a n\rangle$, and $R^{(n)}_{badc}$ is built from the invariant metric, so the extrinsic curvature of Eq.~\eqref{eq:defect} is invariant term by term.

The complete third-order coefficient is invariant as well. Every term of the hierarchy that carries an intraband connection enters through a difference $\xi^a_{n_i}-\xi^a_{n_{i+1}}$ taken along the closed chain $n\to l\to m\to n$ of virtual transitions. Under Eq.~\eqref{eq:sm_gauge} such a difference shifts by $-(\partial_a\theta_{n_i}-\partial_a\theta_{n_{i+1}})$, and these shifts sum to zero around the closed chain; the interband factors carry the phases $e^{i(\theta_{n_{i+1}}-\theta_{n_i})}$, whose product around the chain is unity. The connection, metric, and virtual-transition terms collected in the ellipsis of Eq.~\eqref{eq:AGN13} are therefore invariant together with the pair-curvature term, so $I(\omega)$ is a gauge-invariant observable. Equivalently, the response depends on the bands only through $g_{ab}$, $\Omega_{ab}$, and their covariant derivatives, which is why $R_{1212}$ can be evaluated from the closed form of Eq.~\eqref{eq:R1212_full}.

\section{Derivation of the dark-band and multiband identities} 

We fix a point $\mathbf k$ and use the adapted frame $\hat{\mathbf d}=\hat{\mathbf z}$; write $\partial_a\hat{\mathbf d}=(u_a,v_a,0)$ (tangent to the unit sphere) and $B=\hat{\mathbf d}\cdot(\partial_x\hat{\mathbf d}\times\partial_y\hat{\mathbf d}) =u_xv_y-v_xu_y$.

With the dark-band projector $P_n=|u_n\rangle\langle u_n|$, $\langle u_m|\partial_a P_n|u_n\rangle=\langle u_m|\partial_a u_n\rangle$. On the subspace $\{|u_n\rangle,|m=\pm1\rangle\}$ the projector acts as $1-(\hat{\mathbf d}\cdot\mathbf S)^2$, so $(\partial_aP_n)|u_n\rangle=-(\hat{\mathbf d}\cdot\mathbf S)(\partial_a\hat{\mathbf d}\cdot\mathbf S)|u_n\rangle$, while $\mathbf s_m=0$ for $|m|\ge2$. Hence $\langle u_m|\partial_a u_n\rangle=\langle u_m|(\partial_aP_n)|u_n\rangle=-m\,(\partial_a\hat{\mathbf d})\cdot\mathbf s_m$ with $\mathbf s_m=\langle u_m|\mathbf S|u_n\rangle$, and $r^a_{mn}=i\langle u_m|\partial_a u_n\rangle=-im\,(\partial_a\hat{\mathbf d})\cdot\mathbf s_m$, $r^b_{nm}=im\,(\partial_b\hat{\mathbf d})\cdot\mathbf s_m^*$. This is the factorization
\begin{equation}
r^a_{mn}r^b_{nm}=(\partial_a\hat{\mathbf d})\cdot s_m\,
(\partial_b\hat{\mathbf d})\cdot s_m^*.
\label{eq:tetrad}
\end{equation}

In the adapted frame $s_m=\langle s,m|\mathbf S|s,0\rangle$ (the SU(2) rotation $e^{-i\phi S_z}e^{-i\theta S_y}$ drops out of the scalar products used below): $s_{\pm1}=\tfrac12\sqrt{s(s+1)}\,(1,\mp i,0)$ and $s_m=0$ for $|m|\ge2$; the null and normalization relations of Eq.~\eqref{eq:tetrad} follow, and the transition-dipole selection rule $s_m\propto\delta_{|m|,1}$ kills every channel with $|\hat{\mathbf d}\cdot\mathbf S|\ge2$ identically.

The coherent states $u_m=e^{-i\phi S_z}e^{-i\theta S_y}|s,m\rangle$ carry the Berry connection $A^{(m)}_a=m\cos\theta\,\partial_a\phi$, hence $\Omega^{(m)}_{xy}=-mB$ and $\Omega^{(n)}_{xy}=0$.

With $c=\sqrt{s(s+1)}$ and $t_a^{(m)}=(\partial_a\hat{\mathbf d})\cdot s_m$: $t_x^{(\pm1)}=\tfrac c2(u_x\mp iv_x)$, $t_y^{(\pm1)}=\tfrac c2(u_y\mp iv_y)$, so that $\sum_{m=\pm1}m\,t_x^{(m)}t_y^{(m)*}=ic^2B/2=ic_sB$ with $c_s=s(s+1)/2$. Then
\begin{equation}
\sum_m K^{mn}_{yxxy}
=-i\sum_m t_x^{(m)}t_y^{(m)*}(\Omega^{(m)}-\Omega^{(n)})
=-i\,(-B)\,(ic_sB)=-c_sB^2.
\label{eq:pair_sum}
\end{equation}

$g^{(n)}_{ab}=\sum_m t_a^{(m)*}t_b^{(m)} =c_s(u_au_b+v_av_b)$, so $\det g^{(n)}=c_s^2B^2$; with $K^{(n)}=2/[s(s+1)]=1/c_s$ from the round-sphere pullback, $R^{(n)}_{1212}=c_sB^2=-\sum_m K^{mn}_{yxxy}$ [Eq.~\eqref{eq:pair_sum}], which is Eq.~\eqref{eq:darkidentity}. The component $(xyyx)$ follows by $x\leftrightarrow y$.

The spin algebra enters only through the bright-space curvature operator. For an arbitrary \(N\)-band Hamiltonian, define $P_n=|u_n\rangle\langle u_n|$, $\bar P_n=1-P_n$, $|\partial_a n\rangle=\bar P_n|\partial_a u_n\rangle$, and $\hat\Omega_{ab}=\sum_m\Omega^{(m)}_{ab}P_m$, where $\Omega^{(m)}_{ab}$ is the Berry curvature of band $m$. Since $|\partial_a n\rangle=-i\sum_{m\ne n}r^a_{mn}|u_m\rangle$ and $\langle\partial_b n|=i\sum_{m\ne n}r^b_{nm}\langle u_m|$,
\begin{equation}
\sum_{m\ne n}K^{mn}_{badc}=-i\sum_{m\ne n}r^b_{nm}r^a_{mn}(\Omega^{(m)}_{dc}-\Omega^{(n)}_{dc})
=-i\langle\partial_b n|(\hat\Omega_{dc}-\Omega^{(n)}_{dc})|\partial_a n\rangle.
\label{eq:sm_general_identity}
\end{equation}
This is exact for every band of every finite-dimensional Hamiltonian; no spin representation or three-band structure is assumed. The right side is the bright-space Berry-curvature operator between the two tangent vectors $\partial_a n$ and $\partial_b n$.

In terms of Eq.~\eqref{eq:defect}, the balanced condition is $Q_n(\hat\Omega_{dc}-\Omega^{(n)}_{dc})Q_n=-\kappa\epsilon_{dc}J$, with $Q_n=1-P_n$ the bright-space projector, $J$ the bright-space generator, $\kappa$ a scalar, and tangent vectors obeying the isotropic tetrad relations of Eq.~\eqref{eq:tetrad}. The spin-$s$ coherent-state derivation above is its canonical realization; a generic model instead carries the extrinsic curvature as an additional geometric contribution of a non-balanced multiband geometry. In the half-filled dark-band protocol with only the two dark-adjacent transitions, $I=-(\pi e^4/12\Gamma\hbar^3)\mathrm{Re}\,\Sigma^{(n)}_{yxxy}$, so the spectral area becomes
\begin{equation}
\int_0^\infty I(\omega)\,d\omega
=\frac{\pi e^4}{12\Gamma\hbar^3}
\int_{\rm BZ}\bigl[R^{(n)}_{1212}-\mathrm{Re}\,\mathcal D^{(n)}_{yxxy}\bigr]d^2k,
\label{eq:sm_defect_area}
\end{equation}
Equation~\eqref{eq:sm_defect_area} is the area sum rule for this protocol; it reduces to Eq.~\eqref{eq:sm_volume} when $\mathcal D=0$. If additional dark-adjacent transitions are resonant, the same identity is applied with the filling weights $f_{mn}$, and the area is no longer the unweighted pair sum alone.

The response component used in the main text is $\mathcal D^{(n)}_{yxxy}=R^{(n)}_{1212}-i\langle\partial_y n|(\hat\Omega_{xy}-\Omega^{(n)}_{xy})|\partial_x n\rangle$. It vanishes if
\begin{equation}
\langle\partial_y n|(\hat\Omega_{xy}-\Omega^{(n)}_{xy})|\partial_x n\rangle
=-iR^{(n)}_{1212}.
\label{eq:sm_zero_criterion}
\end{equation}
This is the exact operator criterion for the measured component. The pair-curvature tensor is the object introduced in Ref.~\cite{Ahn2022}, and the statement here is its collapse to the single-band Riemann tensor. The criterion therefore depends on the bright subspace rather than on the dark-band QGT alone. A $k$-dependent unitary rotation $U(\mathbf k)$ of the bright subspace leaves the dark projector $P_n$, and hence $g^{(n)}_{ab}$, $\Omega^{(n)}_{ab}$, and $R^{(n)}_{1212}$, invariant, but changes the bright-space Berry-curvature operator $\hat\Omega_{ab}$ and therefore $\mathcal D^{(n)}_{yxxy}$. A classification based only on dark-band geometry is therefore incomplete, and the complete criterion must include the bright-space operator. The balanced condition of Eq.~\eqref{eq:defect} supplies a sufficient structural condition.

For $N=2$, the two Berry curvatures satisfy $\Omega^{(m)}_{xy}=-\Omega^{(n)}_{xy}$, the QGT obeys $Q^{(n)}_{yx}=g^{(n)}_{xy}+i\Omega^{(n)}_{xy}/2$, and $R^{(n)}_{1212}=(\Omega^{(n)}_{xy})^2$. Hence
\begin{equation}
\sum_{m\ne n}K^{mn}_{yxxy}
=-R^{(n)}_{1212}+2i\,g^{(n)}_{xy}\Omega^{(n)}_{xy}.
\label{eq:sm_two_band_identity}
\end{equation}
Therefore $\mathrm{Re}\sum_mK^{mn}_{yxxy}=-R^{(n)}_{1212}$ exactly for either band of any two-band model with $\det g^{(n)}>0$, and the imaginary part is the metric--curvature cross term $2g^{(n)}_{xy}\Omega^{(n)}_{xy}$ in the \(k_x,k_y\) frame. The latter does not enter the area sum rule; it is the antisymmetric part of the pair response and is fixed by the same QGT. For the measured component the extrinsic curvature $\mathcal D^{(n)}_{yxxy}=2ig^{(n)}_{xy}\Omega^{(n)}_{xy}$ is purely imaginary, so it vanishes if and only if $g^{(n)}_{xy}\Omega^{(n)}_{xy}=0$; for a Chern band with $\Omega^{(n)}_{xy}\neq0$ this holds only in the frame where $g^{(n)}_{xy}=0$, while the full tensor extrinsic curvature remains nonzero in other components unless $\Omega^{(n)}_{xy}=0$.

The purely imaginary character controls the sum rule. Write the general decomposition as $\Sigma^{(n)}_{yxxy}\equiv\sum_mK^{mn}_{yxxy}=-R^{(n)}_{1212}+\mathcal D^{(n)}_{yxxy}$. The measured injection signal is proportional to $-\mathrm{Re}\,\Sigma^{(n)}_{yxxy}=R^{(n)}_{1212}-\mathrm{Re}\,\mathcal D^{(n)}_{yxxy}$. For $N=2$, $\mathrm{Re}\,\mathcal D=0$ identically, so the spectral weight contains the full Riemann tensor without any extrinsic curvature subtraction. Since $K=4$ and $\det g=(\Omega^{(n)}_{xy})^2/4$ for a two-band model, $R^{(n)}_{1212}=K\det g$ and
\begin{equation}
\int_0^\infty I(\omega)\,d\omega
=\frac{\pi e^4}{12\Gamma\hbar^3}\int_{\rm BZ}R^{(n)}_{1212}\,d^2k
=\frac{\pi e^4K}{12\Gamma\hbar^3}\mathcal V_{\rm det}^{(n)}.
\label{eq:sm_two_band_volume}
\end{equation}
If $\mathcal D$ had a real part, the area would instead be proportional to $K\mathcal V_{\rm det}-\int\mathrm{Re}\,\mathcal D\,d^2k$, and the determinant-weighted volume could not be extracted without a separate extrinsic curvature measurement. It is therefore the purely imaginary two-band extrinsic curvature that makes the area sum rule survive.

Ref.~\cite{Ahn2022} gives $K^{mn}_{badc}=2iQ^n_{ba}\Omega^{(n)}_{dc}$ for a two-band pair. For the $(yxxy)$ component, $Q^n_{yx}=g^{(n)}_{xy}+i\Omega^{(n)}_{xy}/2$, so
\begin{equation}
K^{mn}_{yxxy}=2iQ^n_{yx}\Omega^{(n)}_{xy}
=-R^{(n)}_{1212}+2i\,g^{(n)}_{xy}\Omega^{(n)}_{xy},
\label{eq:ahn_compare}
\end{equation}
which is Eq.~\eqref{eq:sm_two_band_identity}. The real-part relation for a single bright pair is prior work. The present result is the different contraction in Eq.~\eqref{eq:darkidentity}: it sums the two dark-adjacent pairs of the spin-$s$ dark band, and the isotropic tetrad makes the sum collapse to $-R^{(n)}_{1212}$. A generic $N$-band model retains the extrinsic curvature of Eq.~\eqref{eq:defect}, so the collapse is distinct from the two-band formula.

For $H_0=\mathbf d\cdot\mathbf S^{(s)}$, the dark-band extrinsic curvature vanishes. Let $\delta H$ preserve the dark state. The identity remains exact if $\delta H$ commutes with the bright-pair projector $P_{\rm br}=P_{+1}+P_{-1}$, so that the pair remains $U(1)$-symmetric and the tetrad remains isotropic. A $U(1)$-breaking perturbation that only rotates the bright pair can still produce a nonzero extrinsic curvature, unless the rotation is pure gauge. The frame-aligned quadrupole $H'=(\hat{\mathbf d}\cdot\mathbf S)^2-\frac23$ preserves the identity, while a frame-misaligned quadrupole breaks it.

\begin{figure}[t]
\includegraphics[width=\columnwidth]{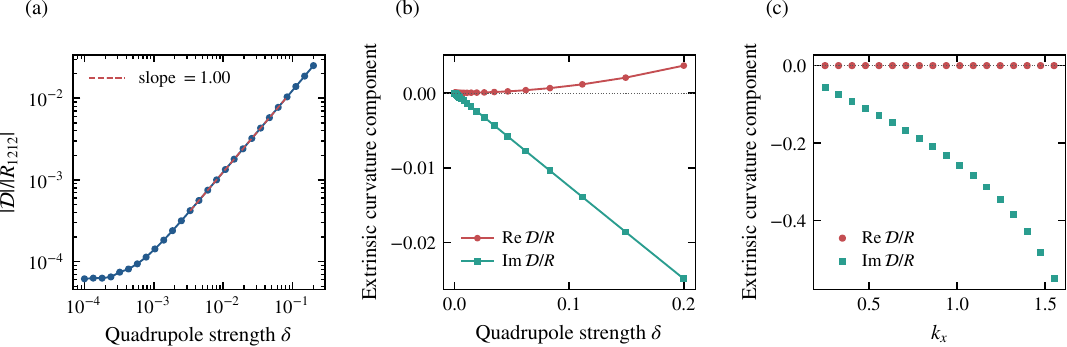}
\caption{(Color online) Extrinsic curvature. (a) Magnitude $|\mathcal D|/|R_{1212}|$ versus bright-pair quadrupole strength $\delta$ on logarithmic scales; the dashed line is a fit to the linear regime with slope $1.00$. (b) Real and imaginary components of the extrinsic curvature versus $\delta$ for the same spin-1 model at fixed $\mathbf k$. (c) Two-band extrinsic curvature versus $k_x$: the real component is zero to $1.9\times10^{-5}$ of $R$, while the magnitude of the imaginary component reaches $0.55R$, as required by $\mathcal D=2ig^{(n)}_{xy}\Omega^{(n)}_{xy}$.}
\label{fig:defect}
\end{figure}

We demonstrate this explicitly with $H(\delta)=H_0+\delta\,P_{\rm br}(S_x^2-S_y^2)P_{\rm br}$ at fixed $\mathbf k$. The projection removes every matrix element to the dark state, so the dark projector, $g^{(n)}_{ab}$, $\Omega^{(n)}_{ab}$, and $R^{(n)}_{1212}$ remain unchanged by construction. The extrinsic-curvature response is dominated by $\mathrm{Im}\,\mathcal D$, while $\mathrm{Re}\,\mathcal D$ enters at higher order. This construction shows that a bright-pair rotation generates the extrinsic curvature while leaving the dark-band geometry fixed, and Fig.~\ref{fig:defect} summarizes it. A generic bright-pair rotation by an angle $\theta$ produces the same linear growth, plotted in Fig.~\ref{fig:identity}(d) of the main text, so the extrinsic curvature tracks the rotation itself and not the choice of generator.

If additional bands are orthogonal to the dark and bright subspaces and have zero transition connection to the dark band, they do not enter either the metric or the curvature operator in Eq.~\eqref{eq:sm_general_identity}. The identity therefore survives an arbitrary spectator sector, including its own dispersion and Berry curvature. This covers multiband models obtained by adding decoupled orbitals, layers, or remote bands to the spin-\(s\) dark sector.

Label the $2s+1$ bands by $m+s=0,\dots,2s$, so that the dark band has index $s$. At $\omega=|\mathbf d|$ only the pairs $(s{+}1,s)$ and $(s,s{-}1)$ are resonant under the filling used above, each with $f_{mn}=+\tfrac12$. Using $K^{nm}=(K^{mn})^*$ and $\mathrm{Im}(iz)=\mathrm{Re}\,z$:
\begin{equation}
\mathrm{Im}\,\sigma^{y;xxy}_{\rm inj}
=\frac{\pi e^4}{6\Gamma\hbar^3}\left(\tfrac12\right)
\mathrm{Re}\bigl[K^{s+1,s}_{yxxy}+K^{s,s-1}_{yxxy}\bigr]
=-\frac{\pi e^4}{12\Gamma\hbar^3}R^{(n)}_{1212},
\label{eq:respderiv}
\end{equation}
so $I(\omega)=-\operatorname{Im}\sigma^{y;xxy}_{\rm inj}=(\pi e^4/12\Gamma\hbar^3)R^{(n)}_{1212}$ by Eq.~\eqref{eq:respderiv}. Equation~\eqref{eq:spectral} then follows from the energy constraint $\delta(\omega-|\mathbf d|)$ and $\int d^2k\,\delta(\omega-|\mathbf d|)\,f =\oint_{|\mathbf d|=\omega}dl\,f/|\nabla_{\mathbf k}|\mathbf d||$. For the linear model $\mathbf d=(vk_x,vk_y,\Delta)$, $\det g^{(n)}=[s(s+1)/2]^2v^4\Delta^2/|\mathbf d|^6$ is constant on the circular contour and $R^{(n)}_{1212}=[s(s+1)/2]\,v^4\Delta^2/|\mathbf d|^6$; the contour integral evaluates to $2\pi\,[s(s+1)/2]\,v^2\Delta^2/\omega^5$, giving Eqs.~\eqref{eq:spectral_ruler} and the $\omega^{-5}$ law.

With $I(\omega)\equiv-\operatorname{Im}\sigma^{y;xxy}_{\rm inj}(\omega)$, integrating Eq.~\eqref{eq:spectral} over $\omega$ and using the coarea formula gives
\begin{equation}
\int_0^\infty I(\omega)\,d\omega
=\frac{\pi e^4}{12\Gamma\hbar^3}\int_{\rm BZ}R^{(n)}_{1212}\,d^2k
=\frac{\pi e^4K^{(n)}}{12\Gamma\hbar^3}\mathcal V_{\rm det}^{(n)},
\label{eq:sm_volume}
\end{equation}
with $\mathcal V_{\rm det}^{(n)}=\int_{\rm BZ}\det g^{(n)}d^2k$. For the linear model, $\det g^{(n)}=c_s^2v^4\Delta^2/|\mathbf d|^6$ and
\begin{equation}
\mathcal V_{\rm det}^{(n)}
=c_s^2v^4\Delta^2\int\frac{d^2k}{(v^2k^2+\Delta^2)^3}
=\frac{\pi c_s^2v^2}{2\Delta^2},
\label{eq:sm_volume_linear}
\end{equation}
so $\int I\,d\omega=\pi^2e^4c_sv^2/(24\Gamma\hbar^3\Delta^2)$, which agrees with the direct integral of Eq.~\eqref{eq:spectral_ruler}. At fixed $\mathbf d$ and filling, the area ratio for $s=1,2,3$ is $1{:}3{:}6$, independent of $\Delta$, $\Gamma$, and the absolute current calibration.

The determinant weight is distinct from the standard Riemannian quantum volume $\mathcal V_g^{(n)}=\int\sqrt{\det g^{(n)}}d^2k$. For the linear model their ratio is fixed by $K^{(n)}$, while both quantities share the same $1{:}3{:}6$ sequence with $s$.

The ellipsis in Eq.~\eqref{eq:AGN13} (Methods of Ref.~\cite{Ahn2022}) collects single-pair products of connections, velocities, and second-order connections. These terms carry a different pair and polarization structure and are subleading in the small-$\Gamma$ band-edge regime, where the Hermitian curvature dominates the injection response \cite{Ahn2022}.

\textbf{Non-Abelian dark subspace.} Let $D$ be an $r$-dimensional degenerate dark subspace with projector $P=P_D$ and bright complement $Q=1-P$. Define the rectangular connection $\mathcal A_a=Q\partial_aP$ and the non-Abelian dark curvature $\Omega^D_{dc}=iP[\partial_dP,\partial_cP]P$. The matrix-valued pair curvature on $D$ is
\begin{equation}
\mathcal K_{badc}
=-i\left[
\mathcal A_b^\dagger\hat\Omega^B_{dc}\mathcal A_a
-(\mathcal A_b^\dagger\mathcal A_a)\Omega^D_{dc}
\right],
\qquad
\hat\Omega^B_{dc}=\sum_{m\in B}\Omega^{(m)}_{dc}P_m.
\label{eq:sm_nonabelian}
\end{equation}
The rectangular block $\mathcal A_b^\dagger\mathcal A_a$ is the non-Abelian quantum geometric tensor of the dark-to-bright mixing; its Hermitian part is metric-like and its anti-Hermitian part carries the non-Abelian Berry curvature.
Its matrix elements are
\begin{equation}
(\mathcal K_{badc})_{\alpha\beta}
=-i\sum_{m\in B}\left[
\Omega^{(m)}_{dc}r^b_{\alpha m}r^a_{m\beta}
-r^b_{\alpha m}\sum_{\gamma\in D}r^a_{m\gamma}
\Omega^D_{dc,\gamma\beta}
\right],
\label{eq:sm_nonabelian_elements}
\end{equation}
which reduces to Eq.~\eqref{eq:sm_general_identity} for $r=1$. A filled dark subspace is read out by $\operatorname{Tr}_D(\rho_D\mathcal K_{badc})$; for uniform filling $\rho_D=P_D/r$. The matrix identity replaces the scalar Riemann tensor by a matrix-valued curvature whenever the dark subspace is degenerate. A scalar component is recovered after resolving the dark bands or when $\hat\Omega^B_{dc}$ and $\Omega^D_{dc}$ act proportionally to the identity on the occupied subspace. 

\textbf{Three-dimensional Riemann tensor.} For a three-dimensional parameter space, define the standard Riemann tensor
\begin{equation}
R^{(n),{\rm std}}_{abcd}=g^{(n)}_{ae}
\left(
\partial_c\Gamma^e_{db}-\partial_d\Gamma^e_{cb}
+\Gamma^e_{cf}\Gamma^f_{db}-\Gamma^e_{df}\Gamma^f_{cb}
\right).
\label{eq:sm_riemann3d}
\end{equation}
The inverse of $g^{(n)}$ is taken on its tangent image at points where the pullback is rank deficient.
The oriented tensor used in Eq.~\eqref{eq:darkidentity} is
$R^{(n)}_{badc}\equiv-R^{(n),{\rm std}}_{badc}$. The pair-curvature contraction obeys
\begin{equation}
\sum_{m\ne n}K^{mn}_{badc}=-R^{(n)}_{badc},
\qquad a,b,c,d=1,2,3.
\label{eq:sm_3d_identity}
\end{equation}
The index order is the one of $K^{mn}_{badc}$. In two dimensions
$R^{(n)}_{yxxy}=+R^{(n)}_{1212}$, so Eq.~\eqref{eq:sm_3d_identity} is
Eq.~\eqref{eq:darkidentity}. For a generic three-dimensional metric the tensor
has six independent components, and Eq.~\eqref{eq:sm_3d_identity} fixes all of
them. The coherent-state family is a rank-two pullback and has a single
independent curvature function; its index components are fixed by that
function. There is no scalar Gaussian curvature in three dimensions;
$K=R_{1212}/\det g$ is a two-dimensional sectional quantity.

For the coherent-state family the metric is a rank-two pullback of the round sphere,
\begin{equation}
R^{(n)}_{badc}=-c_s\left[
(\partial_b\hat{\mathbf d}\cdot\partial_d\hat{\mathbf d})
(\partial_a\hat{\mathbf d}\cdot\partial_c\hat{\mathbf d})
-(\partial_b\hat{\mathbf d}\cdot\partial_c\hat{\mathbf d})
(\partial_a\hat{\mathbf d}\cdot\partial_d\hat{\mathbf d})
\right],
\label{eq:sm_3d_coherent}
\end{equation}
with $c_s=s(s+1)/2$. The radial direction is a kernel of the pullback, so the full tensor is the curvature of the two-dimensional coherent-state manifold embedded in three momentum dimensions. The component $R^{(n)}_{yxxy}$ is the one used in the two-dimensional response. The remaining index components are determined by the same round-sphere curvature and are not independent sectional curvatures.

\section{Realizations and measurability of the extrinsic curvature}
\label{app:realizations}

This section addresses two practical questions: how the bright-pair rotation is realized in a tight-binding model, and how large the extrinsic curvature can be when the coherent-state condition is relaxed.

\textbf{Realization of the bright-pair rotation.} The family $H(\theta)=e^{i\theta Q_{\rm br}}H_0e^{-i\theta Q_{\rm br}}$ is a static change of basis inside the bright block; the eigenvalues and the crystal are unchanged. In the frame $\hat{\mathbf d}=\hat{\mathbf z}$ the generator is $Q_{\rm br}=P_{\rm br}(S_x^2-S_y^2)P_{\rm br}=\tfrac12(S_+^2+S_-^2)$: $S_\pm^2$ shifts $m$ by $\pm2$ and annihilates $|0\rangle$, so $\langle u_0|Q_{\rm br}|u_{\pm1}\rangle=0$ and the dark projector is invariant to all orders. For $H=H_0+\delta Q_{\rm br}$ the bright block in the basis $\{|+1\rangle,|-1\rangle\}$ reads $\begin{pmatrix}E&\delta\\ \delta&-E\end{pmatrix}$ with $E=|\mathbf d|$; its eigenstates are rotated by $\theta$ with $\tan2\theta=\delta/E$ and the bright eigenvalues split to $\pm\sqrt{E^2+\delta^2}$. In the orbital basis where $S_z=\mathrm{diag}(1,0,-1)$, $Q_{\rm br}$ is the off-diagonal hopping $|+1\rangle\langle-1|+|-1\rangle\langle+1|$. For the three-site dice model at $\Delta=0$ this is the direct rim--rim hopping $|A\rangle\langle C|+|C\rangle\langle A|$; the second component $\{S_x,S_y\}$, rotated together with $S_x^2-S_y^2$ into the local frame of $\hat{\mathbf d}(\mathbf k)$, supplies the general $\mathbf k$-dependent generator. In a real lattice a short-range hopping or a uniform strain also has matrix elements between the dark state and the bright pair at general $\mathbf k$, and those matrix elements deform $P_n$, $g^{(n)}$, and $R^{(n)}$ themselves. The extrinsic curvature isolates the bright-projected part; its linear growth with $\delta$ in Fig.~\ref{fig:defect}(a) and with $\theta$ in Fig.~\ref{fig:identity}(d) of the main text is the signature of the hopping-induced mixing, while the dark-mixing part appears separately as a change of $g^{(n)}$.

\textbf{Simple tight-binding realizations: coherent and near-coherent models.} The coherent-state family is an algebraic condition rather than a property of one lattice. A three-band Bloch Hamiltonian has the dark band as an $m=0$ spin-1 coherent state for every $\mathbf k$ precisely when, at each $\mathbf k$, its eigenstates are the triad obtained by rotating $(|{+1}\rangle,|0\rangle,|{-1}\rangle)$ onto the axis $\hat{\mathbf D}(\mathbf k)$. Equivalently,
\begin{equation}
H(\mathbf k)=a(\mathbf k)\mathbf{1}+b(\mathbf k)\,\hat{\mathbf D}(\mathbf k)\cdot\mathbf S
+c(\mathbf k)\Bigl[\bigl(\hat{\mathbf D}(\mathbf k)\cdot\mathbf S\bigr)^2-\tfrac23\mathbf{1}\Bigr],
\label{eq:sm_coherent_triad}
\end{equation}
where $\mathbf S=(S_x,S_y,S_z)$ are the spin-1 matrices and $\mathbf D$ is the vector field written $\mathbf d$ in the spin-$s$ sections. The $c$ term is the $\Delta m=0$ rank-2 quadrupole aligned with $\hat{\mathbf D}$; it shifts bright and dark eigenvalues without changing any eigenstate. A general traceless $3\times3$ Hermitian matrix has eight components: three spin-1 and five rank-2 quadrupoles. In the local frame of $\hat{\mathbf D}$, Eq.~\eqref{eq:sm_coherent_triad} keeps the three spin components and the single aligned quadrupole. The two $\Delta m=\pm2$ components rotate the bright pair without touching the dark state and generate the extrinsic curvature $\mathcal D$ at fixed dark projector; the two $\Delta m=\pm1$ components mix dark and bright and deform $P_n$, $g^{(n)}$ and $R^{(n)}$ themselves. By near-coherent we mean that the non-aligned quadrupole part is small compared with the spin-1 part, so the triad of Eq.~\eqref{eq:sm_coherent_triad} is recovered as the deformation is switched off. The minimal form is $c=0$, $H=\varepsilon_0+\mathbf D\cdot\mathbf S$, which carries a zero-energy flat dark band.

\textbf{One orbital per site.} With one orbital per site and three sites per cell the Bloch Hamiltonian is a $3\times3$ hopping matrix. The minimal exact realization is the dice ($\mathrm{T}_3$) lattice written in the basis $(A,B,C)$ with $A,C$ the two rim sites and $B$ the hub:
\begin{equation}
H_{\rm dice}(\mathbf k)=\begin{pmatrix}
\Delta(\mathbf k)&t\,d(\mathbf k)&0\\
t\,d^*(\mathbf k)&0&t\,d(\mathbf k)\\
0&t\,d^*(\mathbf k)&-\Delta(\mathbf k)
\end{pmatrix},
\qquad
d(\mathbf k)=1+e^{i\mathbf k\cdot\mathbf a_1}+e^{i\mathbf k\cdot\mathbf a_2}.
\label{eq:sm_dice_tb}
\end{equation}
The two entries connecting the hub to the rims are the same complex function, so identifying $(A,B,C)$ with $(|{+1}\rangle,|0\rangle,|{-1}\rangle)$ casts Eq.~\eqref{eq:sm_dice_tb} into $H=\mathbf D\cdot\mathbf S$ with $|D_x+iD_y|=\sqrt2\,t\,|d(\mathbf k)|$ (the phase of $D_x+iD_y$ follows $d(\mathbf k)$ up to the fixed basis convention) and $D_z=\Delta(\mathbf k)$. Since the site energies deviate from a common constant only as $(\Delta,0,-\Delta)$, i.e. along $S_z$, this is exact for any real $\Delta(\mathbf k)$: a constant staggered rim potential, a $\mathbf k$-dependent mass, or a common phase added to the two hub hoppings all keep the model in the family. The dark band is the zero-energy $m=0$ coherent state along $\hat{\mathbf D}(\mathbf k)$, with $g^{(0)}_{ij}=\partial_i\hat{\mathbf D}\cdot\partial_j\hat{\mathbf D}$, $K^{(1)}=1$, and $R^{(0)}_{1212}=\det g^{(0)}$. Two conditions matter: star connectivity (no rim--rim term) and equal hub--rim coupling amplitudes, the latter enforced by the $C_3$ symmetry of the dice lattice. A hub potential or a general diagonal potential pattern contains a non-aligned rank-2 quadrupole and leaves the family, except at special $\mathbf k$.

The Lieb lattice has the same star connectivity with one orbital per site but $h_1\neq h_2$:
\begin{equation}
H_{\rm Lieb}(\mathbf k)=\begin{pmatrix}
0&h_1(\mathbf k)&0\\
h_1^*(\mathbf k)&0&h_2(\mathbf k)\\
0&h_2^*(\mathbf k)&0
\end{pmatrix},
\qquad
h_1=2t_x\cos(k_x/2),\quad h_2=2t_y\cos(k_y/2).
\label{eq:sm_lieb}
\end{equation}
Its zero-energy flat band persists for all $\mathbf k$ because the matrix is bipartite with zero diagonal, but its eigenvector $(h_2,0,-h_1)$ is an $m=0$ coherent state only when $|h_1|=|h_2|$ (with $t_x=t_y$: on $\cos(k_x/2)=\pm\cos(k_y/2)$, e.g. $k_x=\pm k_y$). Near $\Gamma$, $h_{1,2}=2t[1-k_{x,y}^2/8+O(k^4)]$, so $|h_1|-|h_2|=O(k^2)$: the Lieb lattice is a near-coherent single-orbital model around $\Gamma$, with the mismatch proportional to the non-aligned quadrupole component $\{S_x,S_z\}$.

Weak deformations of the dice lattice give controlled near-coherent models. A rim--rim hopping $t'(|A\rangle\langle C|+\mathrm{h.c.})$ adds a rank-2 quadrupole in the site basis, proportional to $S_x^2-S_y^2$. Relative to the local frame of $\hat{\mathbf D}(\mathbf k)$ it contains an aligned component, the $\Delta m=\pm2$ bright-pair generators, and, at general $\mathbf k$, $\Delta m=\pm1$ dark--bright mixing; the same three pieces appear for unequal hub hoppings $t_{AB}\neq t_{BC}$, which add a $\{S_x,S_z\}$-type quadrupole. For small $t'$ or small hopping asymmetry the model is near-coherent. The $\Delta m=\pm2$ piece is the lattice counterpart of the bright-pair rotation studied above and produces $\mathcal D$ linearly, while the $\Delta m=\pm1$ piece accounts for the accompanying change of $g^{(n)}$ and $R^{(n)}$; a purely bright-block deformation at every $\mathbf k$ requires projecting onto $P_{\rm br}$, which is a model construction used in the calculations rather than a short-range hopping.

\textbf{Several orbitals per site.} The same matrix is a legitimate multiorbital Hamiltonian when the three entries label local orbitals on a single Bravais-lattice site rather than sublattices: three orbitals forming a spin-1 triplet, for instance an effective $p$ shell or a $t_{2g}$ triplet, with onsite energies $(\Delta,0,-\Delta)$ and interorbital hoppings whose $3\times3$ structure carries the same complex function $h(\mathbf k)$ on the $(|{+1}\rangle,|0\rangle)$ and $(|0\rangle,|{-1}\rangle)$ bonds. Then Eq.~\eqref{eq:sm_dice_tb} with $td\to h$ is realized on a lattice with one site per cell, and Eq.~\eqref{eq:sm_coherent_triad} holds exactly for any $h(\mathbf k)$; the flat dark band and $K^{(1)}=1$ do not require sublattices. For integer $s>1$ the same construction uses $2s+1$ orbitals and $H=\mathbf D(\mathbf k)\cdot\mathbf S^{(s)}$, with $s=1$ minimal. An exactly decoupled spectator orbital changes nothing; weak hybridization of the bright-block orbitals with a remote orbital adds a small non-aligned quadrupole and gives a near-coherent multiorbital model with $\mathcal D$ linear in the hybridization, while the dc-visible $\mathrm{Re}\,\mathcal D$ is $O(\delta^2)$ for the pure bright-pair channel discussed in the Supplemental Material. Finally, two orbitals (or two sites) give the separate $N=2$ class, which obeys $R_{1212}=4\det g$ and $\mathrm{Re}\,\mathcal D=0$ identically without a spin-1 triad.

\begin{table}[t]
\centering
\caption{Representative tight-binding realizations of the coherent and near-coherent regimes.}
\label{tab:tbmodels}
\begin{tabular}{@{}p{0.25\textwidth}p{0.22\textwidth}p{0.45\textwidth}@{}}
\hline
Model & orbitals / cell & Status \\
\hline
Dice ($\mathrm{T}_3$) & 1 orbital, 3 sites & exact coherent triad; $D_x+iD_y=\sqrt2\,t\,d(\mathbf k)$, arbitrary $\Delta(\mathbf k)$; $K^{(1)}=1$ \\
Lieb & 1 orbital, 3 sites & near-coherent near $\Gamma$; exact on $\cos(k_x/2)=\pm\cos(k_y/2)$ \\
Dice $+\,t_{AC}$ or $t_{AB}\neq t_{BC}$ & 1 orbital, 3 sites & near-coherent; rank-2 quadrupole deformation \\
Three-orbital star & 3 orbitals, 1 site & exact coherent triad for any $h(\mathbf k)$ \\
Three-orbital $+$ weak 4th orbital & 4 orbitals, 1 site & near-coherent; $\mathcal D$ linear in the hybridization \\
Two-band & 2 orbitals or 2 sites & separate exact class: $\mathrm{Re}\,\mathcal D=0$, $R_{1212}=4\det g$ \\
\hline
\end{tabular}
\end{table}

\section{Line shape and detection channels}
\label{app:critical}

This section derives the contour integral behind the measured line shape, the effect of a finite optical linewidth, and the checks against the exactly solvable linear model.

The coarea formula of Eq.~\eqref{eq:spectral} turns the zone integral into a contour integral, which is regular wherever $\nabla_{\mathbf k}d\neq0$.

A finite optical linewidth $\Gamma_{\rm opt}$ replaces the delta function by a Lorentzian,
\begin{equation}
\delta(\omega-d)\longrightarrow
\frac{1}{\pi}\frac{\Gamma_{\rm opt}}{(\omega-d)^2+\Gamma_{\rm opt}^2},
\label{eq:sm_broad}
\end{equation}
which rounds the threshold and preserves the integrated weight.

For $\mathbf d=(vk_x,vk_y,\Delta)$ the band edge sits at $\mathbf k=0$, where $|\mathbf d|=\Delta$ and the Hessian of $|\mathbf d|$ is isotropic, $H_{ij}=(v^2/\Delta)\delta_{ij}$, and
\begin{equation}
R_0=K\det g\bigr|_{\mathbf k=0}
=\frac{1}{c_s}\left(c_s^2\frac{v^4}{\Delta^4}\right)
=\frac{c_sv^4}{\Delta^4},
\qquad c_s=\frac{s(s+1)}{2}=\frac{1}{K^{(n)}}.
\label{eq:sm_linear_R0}
\end{equation}
The step coefficient at threshold is therefore
\begin{equation}
\frac{2\pi R_0}{\sqrt{\det H}}
=\frac{2\pi c_sv^2}{\Delta^3},
\label{eq:sm_linear_step}
\end{equation}
and multiplication by $\pi e^4/(12\Gamma\hbar^3)$ reproduces the $\omega\to\Delta^+$ limit of Eq.~\eqref{eq:spectral_ruler}. At high frequency the same model gives $R\propto\Delta^2/\omega^6$, $dl\propto\omega$, and $|\nabla d|\propto v$, hence $I\propto\Delta^2\omega^{-5}$.

Equation~\eqref{eq:spectral_ruler} gives
\begin{equation}
\frac{\omega^5I(\omega;\Delta)}{\Delta^2}
=\frac{\pi^2e^4v^2}{6\Gamma\hbar^3K^{(n)}}\Theta(\omega-\Delta),
\label{eq:sm_collapse}
\end{equation}
so the prefactor is independent of $\Delta$ at fixed $s,v,\Gamma$. For any two gaps, the rescaled curves of Eq.~\eqref{eq:sm_collapse} therefore coincide above the larger gap. In practice $\Delta$ is tuned by a gate or by strain, and the collapse is tested at fixed $\Gamma/v$; a drift of the collapse with $\Delta$ indicates a non-linear correction to the dispersion or a change in the response normalization.

We connect the current of Eq.~\eqref{eq:spectral} to measurable signals: the emitted THz field, the all-electrical dc Hall channel, and the double lock-in that isolates it.

\textbf{THz emission.} A transient current $j(t)$ emits a far field whose Fourier component is
\begin{equation}
\tilde E_{\rm THz}(\omega)\propto-i\omega\,\tilde j(\omega),
\label{eq:sm_thz}
\end{equation}
so the emitted intensity is $|\tilde E_{\rm THz}|^2\propto\omega^2|\tilde j|^2$. After deconvolving the pump autocorrelation and the detector response, the helicity-odd and bias-odd part of the phase-resolved field follows the signed $I(\omega)$ through $\tilde j=i\tilde E_{\rm THz}/\omega$; if only the intensity is recorded, $|\tilde E_{\rm THz}|^2/\omega^2\propto|\tilde j|^2$ still tests the amplitude and edge, but not the sign. The waveform reverses with helicity and with bias, and the spectrum contains the gap edge and the $\omega^{-5}$ tail of Eq.~\eqref{eq:spectral_ruler}. Phonon absorption, contact photocurrents, and heating are even in one or both signs and are removed by the double lock-in.

\textbf{All-electrical third-order nonlinear Hall response.} Let the total field be
\begin{equation}
\mathbf E(t)=\bigl(E_x^{dc}+E_x^\omega e^{-i\omega t}+{\rm c.c.}\bigr)\hat{\mathbf x}
+\bigl(E_y^\omega e^{-i\omega t}+{\rm c.c.}\bigr)\hat{\mathbf y}.
\label{eq:sm_fields}
\end{equation}
The dc part of the third-order current along $y$ is the cross term with one dc field and one positive- and one negative-frequency component. With the symmetrized response convention of Eq.~\eqref{eq:AGN13},
\begin{equation}
j_y^{(3),DC}=\frac12\operatorname{Re}\left[
\sigma^{y;xxy}_{\rm inj}(\omega)E_x^{dc}E_x^\omega(E_y^\omega)^*\right].
\label{eq:sm_allelec}
\end{equation}
For circular polarization $E_y^\omega=iE_x^\omega$,
\begin{equation}
j_y^{(3),DC}=\frac12|E_x^\omega|^2E_x^{dc}
\operatorname{Im}\sigma^{y;xxy}_{\rm inj}(\omega).
\label{eq:sm_allelec_circ}
\end{equation}
The opposite helicity flips the sign. In the injection-dominated regime of Eq.~\eqref{eq:AGN13}, the dc field and the ac polarization enter through $E_x^{dc}|E_\omega|^2$, so Drude, phonon, contact, heating, and nonlocal backgrounds are separated by their frequency, polarization, and bias dependence. A dc Hall voltage that is odd in both helicity and bias tests the electrical counterpart of the dark-band injection response. A microwave-driven superconducting qutrit lattice or a gate-defined semiconductor superlattice with synthetic dice coupling provides a direct test bed.

\textbf{Double lock-in.} The four-point combination of Eq.~\eqref{eq:lockin} is the mixed second difference in helicity and static-field polarity, and it is odd under either reversal. Among the four channels classified in the main text, only the injection term is odd in both, so it survives the combination. In practice the combination is implemented by modulating the helicity and the bias at two different frequencies and demodulating at the sum and difference frequencies.

\textbf{Measurement sequence.} The lock-in of Eq.~\eqref{eq:lockin} suggests a two-step sequence. (i) Scan the pump through the predicted edge at zero bias, then apply a small dc bias and form the four-point combination; the difference rejects the magnetic circular dichroism background, heating, photovoltaic response, and contact asymmetries. (ii) Repeat at two gaps or in two spin-$s$ realizations; the rescaling of the whole line shape is the signature of the geometric contour weight. The sequence uses global electrical contacts and circular polarization, so it needs neither QGT tomography nor phase-resolved wavefunction reconstruction.

\end{document}